\documentclass[11pt]{article}
\makeatletter
\g@addto@macro\bfseries{\boldmath}
\makeatother

\usepackage{amsmath, amsfonts, amssymb, array}
\usepackage{mathrsfs}
\usepackage{slashed}
\usepackage{multirow}
\newcolumntype{C}[1]{>{\centering\let\newline\\\arraybackslash\hspace{0pt}}m{#1}}
\usepackage[english]{babel}
\usepackage[autostyle]{csquotes}
\usepackage{float}
\usepackage{mathtools}
\usepackage{graphicx}
\usepackage{amssymb}
\usepackage{amsthm}
\usepackage{amsmath}
\usepackage{slashed}
\usepackage{color}
\usepackage{tensor}
\usepackage{bbold}
\usepackage{comment}
\usepackage[normalem]{ulem}
\usepackage[hang,flushmargin]{footmisc} 
\usepackage[dvipsnames]{xcolor}
\definecolor{myblue}{RGB}{30,80,200}
\usepackage[
    colorlinks=true,
    linkcolor=myblue,
    citecolor=myblue,
    urlcolor=myblue
]{hyperref}
\newcommand{\Dslash}{\not{\hbox{\kern-3.5pt $D$}}}
\newcommand{\vslash}{\not{\hbox{\kern-2pt $v$}}}

\allowdisplaybreaks[3]

\begin{document}

\vspace{15mm}

\begin{center}
    {\LARGE \sc Higher-derivative $N=4$ supergravity\\[4mm] from conformal supergravity}
    \\[13mm]

{\large
Franz Ciceri${}^{\dagger}$ and Bindusar Sahoo${}^\ddagger$}

\vspace{8mm}
{\it ${}^\dagger$ Okinawa Institute of Science and Technology\\1919-1 Tancha, Onna-son, Okinawa 904-0495, Japan}\\[2ex]
${}^\ddagger${\it  School of Physics, Indian Institute of Science Education and Research\\
Thiruvananthapuram 695551, India}

\end{center}

\vspace{10mm}

\begin{center} 

\vspace{6mm}

\begin{tabular}{p{14cm}}
{We derive the family of higher-derivative invariants of four-dimensional $N=4$ Poincar\'e supergravity, parametrized by a holomorphic function of the $\mathrm{SU}(1,1)/\mathrm{U}(1)$ scalars, together with their couplings to vector multiplets. They are obtained from $N=4$ conformal supergravity through an iterative elimination of the auxiliary fields, so that supersymmetry is guaranteed by construction. We give the bosonic Lagrangian explicitly up to four derivatives. For pure supergravity with a constant function, we show that every solution of the two-derivative theory also solves the full higher-derivative theory.}
\end{tabular}
\vspace{5mm}
\end{center}

\begingroup
\renewcommand\thefootnote{}
\footnotetext{\small\texttt{franz.ciceri@oist.jp}\\
\texttt{bsahoo@iisertvm.ac.in}}
\endgroup

\thispagestyle{empty}

\newpage
\setcounter{page}{1}


\setcounter{tocdepth}{2}
 \tableofcontents

\vspace{5mm}
\noindent\rule{\textwidth}{1.5pt}

\section{Introduction}
\label{sec:introduction}

Four-dimensional supergravity theories exist for $1 \leq N \leq 8$, and their structure becomes increasingly rigid as the number of supercharges grows. For $N \leq 3$, scalar fields enter the theory only through the coupling to matter multiplets, while from $N=4$ onward they belong to the gravity multiplet itself. The $N=4$ gravity multiplet contains a complex scalar parameterizing the coset space $SU(1,1)/U(1)$ \cite{Das:1977uy,Cremmer:1977tt}, while the seventy scalars of the maximal $N=8$ theory parametrize $E_{7(7)}/SU(8)$ \cite{Cremmer:1979up,deWit:1982bul}. For $N \geq 4$, scalar couplings are therefore an intrinsic feature of the gravitational dynamics, and the non-compact isometries of the scalar manifold, which act on the vector fields as electric-magnetic duality rotations \cite{Gaillard:1981rj}, constrain the possible interactions.

In string theory, two-derivative supergravity arises in the low-energy limit, and the finite string length generates an infinite series of higher-derivative corrections \cite{Gross:1986mw}. These corrections modify the Bekenstein--Hawking area law through Wald's formula \cite{Wald:1993nt}, and have made possible precise comparisons between the macroscopic and microscopic entropies of BPS black holes \cite{Maldacena:1997de,LopesCardoso:1998tkj,Sen:2005wa,Sen:2007qy}. In holography, they capture the first subleading corrections in the large $N$ expansion of the dual field theory \cite{Bobev:2020egg,Bobev:2021oku,Cassani:2022lrk}. It is therefore interesting to study them directly in supergravity, where their form is constrained by supersymmetry (see \cite{Ozkan:2024euj} for a recent survey). The corresponding invariants also provide candidate counterterms for divergences and anomalies in perturbative supergravity.

The systematic construction of such higher-derivative invariants is, however, notoriously difficult when supersymmetry is realized only on-shell. In that case the transformation rules are tied to a specific action, and both must be modified simultaneously, order by order in the derivative expansion. Off-shell formulations remove this difficulty by introducing auxiliary fields in order to close the algebra without imposing the field equations. In four dimensions, the most prominent off-shell framework is the superconformal multiplet calculus \cite{Kaku:1978ea,Freedman:2012zz}, in which some of the matter multiplets coupled to the Weyl multiplet act as compensators for the extra superconformal symmetries. Such frameworks only exists for $N \leq 4$, since no consistent conformal supergravity is known beyond $N=4$ \cite{Fradkin:1985am}.

$N=4$ supergravity therefore sits at a crossroads. It is simultaneously the smallest theory whose gravity multiplet contains scalar fields and the largest one admitting an off-shell superconformal formulation. This makes it possible to systematically construct invariants in which curvature-squared terms are multiplied by non-trivial functions of these scalars. The existence of such invariants was established in \cite{Bossard:2012xs,Bossard:2013rza} using on-shell superspace, for an arbitrary (anti)holomorphic function of the scalars, but only some of their terms were given explicitly.

On the superconformal side, all the required ingredients are available. The $N=4$ Weyl multiplet was constructed in \cite{Bergshoeff:1980is} and coupled to vector multiplets in \cite{deRoo:1984zyh}, where six of them act as compensators to describe the two-derivative Poincar\'e theory. An $\mathrm{SU}(1,1)$ invariant action for the Weyl multiplet itself was obtained in \cite{Buchbinder:2012uh,Ciceri:2015qpa}, and the most general family of $N=4$ conformal supergravity actions was constructed in \cite{Butter:2016mtk,Butter:2019edc}. This family is characterized by an arbitrary holomorphic function of the coset scalars and preserves the rigid $\mathrm{SU}(1,1)$ invariance only when the function is constant. 

A first motivation for studying these invariants comes from the potential one-loop anomaly of $N=4$ supergravity in a $\mathrm{U}(1)$ subgroup of the rigid $\mathrm{SU}(1,1)$ duality group \cite{Marcus:1985yy,Carrasco:2013ypa}, to which the four-loop ultraviolet divergence of the theory appears to be tied \cite{Bern:2013uka}. Evidence was given in \cite{Bern:2017rjw} that the anomalous one-loop amplitudes can be cancelled by a finite local counterterm (see also \cite{Bossard:2012xs,Bossard:2013rza}). Its supersymmetric completion should correspond to one of the invariants derived in this paper, for a specific choice of the holomorphic function. A second motivation arises from black hole physics in $N=4$ string vacua. Most of the existing macroscopic computations of subleading corrections to the entropy rely on a truncation to $N=2$ supergravity, in which part of the $N=4$ gravity multiplet is discarded \cite{LopesCardoso:1999fsj,LopesCardoso:2006ugz,deWit:2007maa}. The invariants derived here are a prerequisite for a treatment carried out directly in the full $N=4$ theory. We come back to both points in the conclusions.

In this paper, we derive the full family of higher-derivative deformations of $N=4$ Poincar\'e supergravity descending from the general conformal supergravity action, together with their couplings to $n_V$ additional vector multiplets. Starting from the superconformal theory with $6+n_V$ vector multiplets, we gauge-fix the superconformal symmetries and eliminate the auxiliary fields through an iterative procedure organized as an expansion in derivatives. Since the conformal supergravity action only involves the off-shell Weyl multiplet, the result is guaranteed to be supersymmetric at every step of the iteration, even though the vector multiplets are realized only on-shell. We present all bosonic terms explicitly up to fourth order in derivatives. We also show that, for the pure theory with a constant holomorphic function, every bosonic solution of the two-derivative theory solves the full higher-derivative theory. 

The remainder of the paper is organized as follows. In Section~\ref{sec:supercon-constr-N=4} we review the $N=4$ vector and Weyl multiplets, as well as two-derivative $N=4$ supergravity in the superconformal frame. In Section~\ref{sec:incl-count} we derive the higher-derivative deformations of the pure theory. We generalize them to include additional vector multiplets in Section~\ref{sec:add_vec}, where we also identify the function corresponding to the tree-level four-derivative heterotic string \cite{Bergshoeff:1989de} on $T^6$. In Section~\ref{cons_trunc} we discuss the higher-derivative corrections on solutions of the two-derivative theory. We conclude in Section~\ref{conclusion} and gather computational details and conventions in the Appendices.

\section{$N=4$ supergravity in the superconformal frame}
\label{sec:supercon-constr-N=4}

In four spacetime dimensions, $N\leqslant4$ Poincar\'{e} supergravity admits an off-shell formulation as a system of one or several matter multiplets coupled to conformal supergravity. In this so-called superconformal frame, the Lagrangian is invariant under local superconformal transformations and involves, besides the propagating matter multiplet fields, the background fields of the Weyl multiplet. Some of the matter fields play the role of compensators for the extra conformal symmetries, in the sense that they can be fixed to constants to recover the local Poincar\'{e} symmetry algebra. In particular, these compensators contain a scalar field that gets fixed to the dimensionful Einstein's constant, thereby breaking the dilatation symmetry. For $N>1$, retrieving the standard form of the Poincar\'{e} supergravity Lagrangian subsequently requires elimination of various auxiliary fields.

For $N<3$, there exist various superconformal formulations of Poincar\'{e} supergravity which rely on different types of matter multiplets coupled to conformal supergravity. In contrast, the superconformal formulations of the pure $N=3$ and $N=4$ Poincar\'{e} theories are unique, and involve respectively three and six abelian vector multiplets in a background of conformal supergravity.\footnote{For $N=3$, this was discussed in \cite{Hegde:2022wnb} which builds upon the development of $N=3$ conformal supergravity \cite{vanMuiden:2017qsh,Hegde:2018mxv,Hegde:2021rte}.} For $N=4$, the two-derivative Lagrangian in the superconformal frame and its equivalence, after gauge fixing and eliminating the auxiliary fields, with that of the standard Poincar\'{e} Lagrangian was presented in \cite{deRoo:1984zyh}. In this section, we review this approach to $N=4$ supergravity at the two-derivative level. We start with a description of the relevant $N=4$ multiplets. Our notation and conventions are detailed in Appendix~\ref{not_conv}.

\subsection{$N=4$ Weyl multiplet}\label{N4Weylmultiplet}
The Weyl multiplet contains fields that describe 128+128 bosonic and fermionic off-shell degrees of freedom. Among them are the gauge fields associated to the local $N=4$ superconformal symmetries which include the vierbein $e_\mu{\!}^a$, the gravitini $\psi_\mu{}^i$, an $\mathrm{SU}(4)$ gauge field
$V_\mu{\!}^i{}_j$, and the gauge field $b_\mu$ associated with
dilatation. As in standard gravity theories, there is also a set of composite gauge
fields, namely the spin connection $\omega_\mu{}^{ab}$, the gauge
field $f_\mu{\!}^a$ associated with conformal boosts, a chiral $\mathrm{U}(1)$ gauge
field $a_\mu$ and the S-supersymmetry gauge field $\phi_{\mu i}$. These do not count as independent degrees of freedom as they can be expressed in terms of the other fields of the multiplet via a set of supercovariant constraints \eqref{eq:consapp}, \eqref{amuconstraint}. In addition to the gauge fields, the Weyl multiplet contains several auxiliary fields which are summarized in Table \ref{table:gaugefields} along with their algebraic restrictions, their $\mathrm{SU}(4)$ representation assignment, their Weyl weight $w$ under local dilatations, and their $\mathrm{U}(1)$ chiral weight $c$. Note that only the positive chirality fermions are displayed. The negative chirality fermions transform under the conjugate $\mathrm{SU}(4)$ representations.
\begin{table}[h!]
 \begin{center}
   \scalebox{0.90}{
 \begin{tabular}{ c | c c l c c c }
 \hline 
 \hline\\[-3mm]
   & Field & Gauge symmetry & Name/Restrictions & $\mathrm{SU}(4)$ & $w$ & $c$ \\[1mm]
 \hline\\[-3mm]
 \multirow{14}{*}{Bosons} & $e_\mu{}^a$ & translations & vierbein & $\mathbf{1}$ & $-1$ & 0 \\[1mm]
 & $\omega_{\mu}{}^{ab}$  & Lorentz & spin connection & $\mathbf{1}$ & 0 & 0 \\[1mm]
 & $b_{\mu}$ & dilatation (D) & dilatational gauge field & $\mathbf{1}$ & 0 & 0 \\[1mm]
 & $V_{\mu}{}^i{}_j$ & SU(4) & $\mathrm{SU}(4)$ gauge field; $V_\mu{}^i{}_i=0$  & $\mathbf{15}$ & 0 & 0 \\[1mm]
 & & &  $V_{\mu}{}_i{}^j\equiv(V_{\mu}{}^i{}_j)^\ast=-V_\mu{}^j{}_i$  & & & \\[1mm]
 & $f_{\mu}{}^a$ & conformal boosts (K) & conformal boosts gauge field & $\mathbf{1}$ & 1 & 0 \\[1mm]
 & $a_\mu$ & U(1)& $\mathrm{U}(1)$ gauge field & $\mathbf{1}$ & 0 & 0 \\[1mm]
 & $\phi_{\alpha}$ & & $\phi_\alpha\,\phi^{\alpha}=1\,,\,\phi^1=\phi_1^*\,,\phi^2=-\phi_2^*$ & $\mathbf{1}$ & 0 & $-1$ \\[1mm]
 & $E_{ij}$ & & $E_{ij}=E_{ji}$ & $\overline{\mathbf{10}}$ & 1 & $-1$ \\[1mm]
 &$T_{ab}{}^{ij}$ & & $\tfrac{i}{2}\varepsilon_{abcd}T^{cd\,ij}=-T_{ab}{}^{ij}$ & $\mathbf{6}$ & 1 & $-1$\\[1mm]
 & & & $T_{ab}{}^{ij}=-T_{ab}{}^{ji}$ & & & \\[1mm]
 & $D^{ij}{}_{kl}$ & & $D^{ij}{}_{kl}=\tfrac14 \varepsilon^{ijmn}\varepsilon_{klpq}D^{pq}{}_{mn}$ & $\mathbf{20}^\prime$ & 2 & $0$ \\[1mm]
 & & & $D_{kl}{}^{ij}\equiv(D^{kl}{}_{ij})^\ast=D^{ij}{}_{kl}$ & & & \\[1mm]
 & & & $D^{ij}{}_{kj}=0$ & & & \\[1.5mm]
 \hline\\[-3mm]
\multirow{4}{*}{Fermions} 
 & $\phi_{\mu i}$ & S-supersymmetry & S-gauge field; $\gamma_5\,\phi_{\mu i}=\phi_{\mu i}$ & $\overline{\mathbf{4}}$ & $\tfrac12$ & $\frac{1}{2}$ \\[1mm]
& $\psi_{\mu}{}^i$ & Q-supersymmetry & gravitini; $\gamma_5\,\psi_{\mu}^i=\psi_\mu^i$ & $\mathbf{4}$ & $-\frac12$ & $-\frac12$ \\[1mm]
& $\Lambda_i$  & & $\gamma_5\Lambda_i=\Lambda_i$ & $\overline{\mathbf{4}}$ & $\tfrac{1}{2}$ & $-\tfrac32$ \\[1mm]
& $\chi^{ij}{}_k$  & & $\gamma_5\chi^{ij}{}_k=\chi^{ij}{}_k$; $\chi^{ij}{}_k=-\chi^{ji}{}_k$ & $\mathbf{20}$ & $\tfrac32$ & $-\tfrac12$ \\[1mm]
& & & $\chi^{ij}{}_j=0$ & & & \\[1.5mm]
 \hline
 \hline
\end{tabular}}
$ $\newline
\caption{Fields and properties of the $N=4$ Weyl multiplet.}
\label{table:gaugefields}
\end{center}
\vspace{-5mm}
\end{table}
The off-shell superconformal transformation rules of the Weyl multiplet fields have been derived in \cite{Bergshoeff:1980is}. We summarize them in Appendix \ref{app:N=4}. 

Among the Weyl multiplet fields, the $\mathrm{SU}(1,1)$ doublet of complex scalars $\phi_\alpha$, with $\alpha=1,2$, plays a distinctive role in the construction of supergravity invariants \cite{Butter:2016mtk}. As explained later on, when transitioning to the Poincar\'{e} frame these scalars become part of the standard $N=4$ supergravity multiplet. This is in contrast with pure $N<4$ Poincar\'{e} supergravities which do not contain any scalar fields.

The scalars $\phi_\alpha$ are charged under the local chiral U(1) symmetry, and are the only non-gauge fields that have a vanishing Weyl weight. In addition, they satisfy the following reality constraint, 
\begin{align}\label{SU11constraint}
\phi^\alpha\phi_\alpha=1\,,\;\;\;\;\text{with}\;\;\phi^\alpha:=\eta^{\alpha\beta}\,\phi_\beta^*\,,
\end{align}
where $\eta^{\alpha\beta}=\text{diag}(1,-1)$ is the $\mathrm{SU}(1,1)$ invariant bilinear form. Their variation under rigid $\mathrm{SU}(1,1)$ and local $\mathrm{U}(1)$ transformation can be summarized by
\vspace*{1mm}
\begin{align}
& U(x):= \begin{pmatrix} \phi_1(x) & -\phi^2 (x)\\ \phi_2(x) & \phi^{1}(x) \end{pmatrix}\;\longrightarrow  \;\mathcal{R} \,U(x)\begin{pmatrix} e^{-i\theta(x)}&0\\0& e^{i\theta (x)}\end{pmatrix}\,,\label{phitransf}
\end{align}

\noindent where $\mathcal{R}\in \mathrm{SU}(1,1)$ and where $\theta(x)$ is the U(1) gauge parameter. The scalars $\phi_\alpha$ therefore  parametrize an SU(1,1)/U(1) coset, for which $U(x)\in \mathrm{SU}(1,1)$ is a representative. In the following, these scalars will be referred to as coset scalars. One is of course free to fix a U(1) gauge, in which case the coset representative is parametrized by a single complex scalar. This is illustrated in Appendix~\ref{sec:coset}, where our results are presented in the so-called triangular gauge, in terms of the standard axion-dilaton field $\tau$.

As usual, the description of the coset scalars dynamics involves the $\mathrm{SU}(1,1)$ invariant (projection of the) Maurer-Cartan form $P_{\mu}$ and its conjugate $(P_\mu)^*:=\bar{P}_{\mu}$, as well as the composite U(1) connection $a_{\mu}$. They are given by
\begin{align}\label{PPA}
P_{a}&=\varepsilon_{\alpha\beta}\,\phi^{\alpha}D_{a}\phi^{\beta} \,,\\[1mm]
\bar{P}_{a}&=-\varepsilon^{\alpha\beta}\phi_{\alpha}D_{a}\phi_{\beta} \,,\\
a_{\mu}&=\mathrm{i}\,\phi^{\alpha}\partial_{\mu}\phi_{\alpha}+\tfrac{\mathrm{i}}{4}\bar{\Lambda}^{i}\gamma_{\mu}\Lambda_{i}\,,\label{eq:amuC}
\end{align}
where the $\mathrm{SU}(1,1)$ invariant antisymmetric tensor satisfies $\varepsilon_{12}=\varepsilon^{12}=1$, while the bar on spinors denotes the Majorana conjugate, see \eqref{eq:Majorana}. We also define $D_\mu=e_\mu{}^a\,D_a$ as the fully supercovariant derivative, which includes the connections for Lorentz, $\rm{SU}(4)\times \rm{U}(1)$, dilatation, conformal boosts, and Q- and S-supersymmetry. In particular, we have
\begin{equation}
    D_\mu\phi_\alpha=\partial_\mu\phi_\alpha+\mathrm i \,a_\mu\phi_\alpha+\frac12\,\varepsilon_{\alpha\beta}\phi^\beta\,\bar\psi_\mu^i\Lambda_i\,.\,
\end{equation}

\subsection{$N=4$ vector multiplet}
The $N=4$ vector multiplet contains an abelian gauge field $A_\mu$, as well as spin-1/2 fields $\psi_i$ and (pseudoreal) scalar fields $\phi_{ij}$ transforming in the $\mathbf{\bar{4}}$ and the $\mathbf{{6}}$ of $\mathrm{SU}(4)$, respectively. In a background of conformal supergravity, these fields are subject to the local $N=4$ superconformal symmetries. They are invariant under conformal boosts and their Weyl and chiral weights, $w$ and $c$, are indicated in Table \ref{table:vmfields}. 
\begin{table}[h!]
 \begin{center}
 \begin{tabular}{ c c c c c c }
 \hline 
 \hline\\[-3.5mm]
 Field & Type & Properties & $\mathrm{SU}(4)$ & $w$ & $c$ \\[1mm]
 \hline\\[-3mm]
 $A_\mu$ & abelian gauge field &  & $\mathbf{1}$ & 0 & 0\\[1mm]
 $\psi_i$ & spin-1/2 & $\gamma_5\psi_i=-\psi_i$ & $\mathbf{\bar 4}$ & $\frac32$ & $-\frac{1}{2}$ \\[1mm]
 $\varphi_{ij}$ & pseudo-real scalars & $\varphi^{ij}\equiv(\varphi_{ij})^*=-\tfrac12\,\varepsilon^{ijkl}\varphi_{kl}$ & $\mathbf{6}$ & 1 & 0 \\[1.5mm]
 \hline
 \hline
\end{tabular}
\caption{Fields and properties of the $N=4$ vector multiplet.}
\label{table:vmfields}
\end{center}
\end{table}
The Q- and S-supersymmetry transformations of the vector multiplet fields involve the Weyl multiplet fields as background fields \cite{deRoo:1984zyh},
\begin{align}
\delta A_\mu&=\,\phi_+\Big(\bar\epsilon^i\gamma_\mu\psi_i-2\bar\epsilon^i\psi_\mu^j\,\varphi_{ij}+\bar\epsilon_i\gamma_\mu\Lambda_j\varphi^{ij}\Big)+\text{h.c.}\,,\label{eq:transA}\\
\delta \psi_i&=-\frac1{2\,\phi_+}\gamma^{ab}\epsilon_i \Big( F_{ab}^+-\frac{\phi_+^*}{4}\bar\Lambda^j\gamma_{ab}\psi_j+\phi_+^* \,T_{ab\,jk}\varphi^{jk}\Big)-2\,\gamma^a\epsilon^jD_a\varphi_{ij}+\epsilon_k\,E_{ij}\varphi^{jk}\nonumber\\
&\;\;\;\;\,+\frac12\epsilon_i\,\bar\Lambda_j\psi^j-\epsilon_j\,\bar\Lambda_i\psi^j+\frac12\gamma^a\epsilon^j\bar\Lambda^k\gamma_a\Lambda_i\,\varphi_{jk}-2\,\varphi_{ij}\eta^j\,,\label{eq:transpsi}\\
\delta \varphi_{ij}&=\,2\,\bar\epsilon_{[i}\psi_{j]}-\varepsilon_{ijkl}\,\bar\epsilon^k\psi^l\,,\label{eq:transphi}
\end{align}
where $\epsilon^i$ and $\eta^i$ are, respectively, the Q- and S-supersymmetry parameters, and where we introduced the superscripts $(-)+$ that generically denote the (anti-)selfdual projection of an antisymmetric tensor, see \eqref{asddef}. This should not be confused with the subscripts of $\phi_{\pm}$, which simply denote linear combinations of the coset scalars
\begin{equation}\label{PHIdef}
\phi_\pm=\phi^1\pm\phi^2\,,\;\;\;\;\phi_\pm^*=\phi_1\mp\phi_2\,.
\end{equation}
The expression of the supercovariant field strength $ F_{\mu\nu}$ and the supercovariant derivative $D_\mu \varphi_{ij}$ appearing in \eqref{eq:transpsi} follow from the variations \eqref{eq:transA} and \eqref{eq:transphi},
\begin{align}
F_{\mu\nu}&=\,2\partial_{[\mu}A_{\nu]}-\phi_+\Big(\bar\psi_{[\mu i}\gamma_{\nu]}\Lambda_j\,\varphi^{ij}+\bar\psi^i_{[\mu }\gamma_{\nu]}\psi_i-\bar\psi_{\mu}^i\psi_\nu^j\,\varphi_{ij}\Big)+\text{h.c.}\,,\label{eq:SCFS}\\
D_\mu\varphi_{ij}&=\,\mathscr{D}_\mu\varphi_{ij}-\bar\psi_{\mu[i}\psi_{j]}+\frac12\varepsilon_{ijkl}\,\bar\psi_\mu^k\psi^l\,.\label{eq:SCDphi}
\end{align} 
We introduced here the derivative $\mathscr{D}_\mu$ which is covariant with respect to all bosonic symmetries but the conformal boosts. As an example, we give 
\begin{equation}\label{mathscrDdef}
\mathscr{D}_\mu\psi_i=\big(\partial_\mu-\frac14\omega_\mu{}^{ab}\gamma_{ab}-\frac32 b_\mu+\frac12\mathrm{i}\,a_\mu\big)\,\psi_i+V_\mu{}^j{}_i\,\psi_j\,.
\end{equation}

An important aspect of the vector multiplet is that the $N=4$ superconformal algebra only closes on-shell on its fields. This means that a set of superconformally invariant field equations for the vector multiplet fields are encoded in the transformation rules \eqref{eq:transA}--\eqref{eq:transphi}. In particular, the commutator of two Q-supersymmetry transformations on $\psi_i$ only closes modulo the field equation for $\psi_i$ itself. Since the transformation rules are linear in the vector multiplet fields, so are the field equations. The associated invariant Lagrangian is therefore quadratic in the vector multiplet fields and involves the non-propagating Weyl multiplet fields as background fields. The generalization of this Lagrangian to several minimally coupled abelian vector multiplets is discussed in the next section.

\subsection{Two-derivative Lagrangian}
\label{sec:vmaction}
The Lagrangian for $6+n_V$ abelian vector multiplets in a background of $N=4$ conformal supergravity was constructed in \cite{deRoo:1984zyh} and reads
\begin{align}
e^{-1}\mathcal{L}_{\rm V}&=-\frac{\phi_-}{4\phi_+}F_{ab}^{I\,+}F^{ab\,J}\,\eta_{IJ}+\frac{1}{4}\varphi^{I}_{ij}\,D^2\varphi^{J}{}^{ij}\,\eta_{IJ}\nonumber \\
&\quad+\frac{1}{8}\varphi^{I}_{ij}\,\varphi^{J}{}^{kl}D^{ij}{}_{kl}\,\eta_{IJ} -\frac{1}{48}\varphi^{I}_{ij}\,\varphi^{J}{}^{ij}\eta_{IJ}\big(E^{kl}E_{kl}-4\,P_a\,\bar P^a\big)\nonumber \\
&\quad -\frac{\phi_+^*}{2\phi_+}T^{ab}{}_{ij} \,T_{ab\,kl}\,\varphi^{I}{}^{ij}\varphi^{J}{}^{kl}\,\eta_{IJ}-\frac{1}{\phi_+}F^{I}_{ab}\,T^{ab}{}_{ij}\,\varphi^{J}{}^{ij}\,\eta_{IJ}+\text{fermions}+\text{h.c}\,,\label{eq:Lvm}
\end{align}
where $D^2=D_aD^a$. The indices $I,J=1,\ldots,6+n_V$ label the different vector multiplets. The SO$(p,q)$ invariant metric $\eta_{IJ}$, with $p+q=6+n_V$, can be chosen diagonal with eigenvalues $\pm 1$ without loss of generality. In this section, we only aim to recover pure $N=4$ Poincar\'{e} supergravity (\textit{i.e.} with no couplings to extra physical vector multiplets), where the gravity multiplet only involves six vector fields. We therefore restrict the following analysis to $n_V=0$, and we pick the six eigenvalues of $\eta_{IJ}$ to be equal to -1. The generalization to $n_V\neq 0$ will be discussed in Section~\ref{sec:add_vec}.

In this section, we closely follow \cite{deRoo:1984zyh} and show that, for $n_V=0$, the Lagrangian \eqref{eq:Lvm} is in fact gauge-equivalent to the standard two-derivative Lagrangian of pure $N=4$ Poincar\'{e} supergravity. Since the latter is only invariant under local super-Poincar\'{e} transformations, we must first impose a set of gauge fixing conditions to break the invariance under conformal boosts, dilatation and S-supersymmetry. These conditions, however, preserve Q-supersymmetry.\footnote{As usual, the original Q-transformations need to be redefined by compensating transformations to preserve the gauge fixing conditions, see \eqref{eq:PSUSY}.} Importantly, they will continue to do so after the inclusion of the higher-derivative deformation discussed in Section~\ref{sec:incl-count}, since the latter only involves the off-shell Weyl multiplet fields and therefore does not modify the supersymmetry transformations. The second step involves showing that the fields not present in the standard Poincar\'{e} Lagrangian can be consistently eliminated using some of the field equations. In contrast to the gauge fixing of conformal symmetries, this second step is clearly sensitive to the addition of a higher-derivative deformation. In the end, however, regardless of whether the deformation is present, the final Poincaré Lagrangian should only depend on the on-shell $N=4$ gravity multiplet fields, which include the vierbein, the gravitini $\psi_\mu^i$, the six vector fields $A_\mu^I$, the spin-1/2 fields $\Lambda_i$, and the coset scalars $\phi_\alpha$. For simplicity, we will not explicitly present the fermionic terms, but we emphasize that the procedure guarantees the $N=4$ supersymmetry of the resulting Poincaré Lagrangian.

Before proceeding, let us briefly comment on the rigid symmetries of the theory in the superconformal frame. When $n_V=0$, the above Lagrangian is invariant under rigid $\mathrm{SO}(6)$ transformations that simply rotate the six vector multiplets. The rigid SU(1,1) transformations, which act on the coset scalars $\phi_\alpha$, are more subtle. They clearly do not leave the terms containing vector fields invariant. However, the six vector fields are subject to electric-magnetic dualities which act as Sp($2,\mathbb{R})\cong\text{SU}(1,1)$ rotations on their field strengths and their duals. As a result, the combined action of $\mathrm{SU}(1,1)$ on the scalars and the field strengths leave the set of field equations and Bianchi identities associated to \eqref{eq:Lvm} invariant. In the superconformal frame, the full on-shell rigid symmetry of the theory is therefore $\text{SU}(1,1)\times \text{SO}(6)$. In the Poincaré frame, it corresponds to the well-known duality symmetry of pure $N=4$ supergravity \cite{Cremmer:1977tt}.

\subsubsection{Superconformal gauge fixing}

We start by fixing the conformal boosts (K). The only field on which they act is the dilatational gauge field and we impose 
\begin{equation}
b_\mu=\,0\,.\label{eq:Kgauge}
\end{equation}
To fix the dilatations (D) and S-supersymmetry, we respectively choose the following gauge conditions
\begin{align}
\varphi^{Iij}\varphi_{ij}^J\,\eta_{IJ}&=-\frac{6}{\kappa^2}\,,\label{eq:Dgauge}\\
\varphi^{Iij}\psi^{J}_{j}\,\eta_{IJ}&=0\,.\label{eq:Sgauge}
\end{align}
where $\kappa^2$ is Einstein's gravitational constant. With this choice of dilatation gauge, the canonically normalized Einstein-Hilbert term of Poincar\'{e} supergravity arises from the kinetic term of the scalars $\varphi_{Iij}$ in \eqref{eq:Lvm}. To see this, we note that 
\begin{equation}
D^2\varphi^{Iij}=\mathscr{D}^2\varphi^{Iij}+f_{\mu}{}^{\mu}\varphi^{Iij}+\text{fermions}\,,
\end{equation} 
 where the appearance of $f_\mu{}^a$ is a consequence of the covariantization under conformal boosts of $D_\mu\varphi^{Iij}$, which itself contains $b_\mu$. As mentioned previously, $f_\mu{}^a$ is a composite gauge field and its expression is given in \eqref{eq:Kgf}. Its trace is proportional to the Ricci scalar such that in the gauge \eqref{eq:Dgauge} the relevant kinetic term in the Lagrangian \eqref{eq:Lvm} reduces to
 \begin{equation}
 \frac14\varphi_{ij}^I\,\varphi^{Jij}\eta_{IJ}f_\mu{}^\mu=\,-\frac1{4\kappa^2} R+\text{fermions}\,.
 \end{equation}
 In the same manner, the expression for the composite S-supersymmetry gauge field $\phi_{\mu i}$ must be systematically substituted in the Lagrangian. The only remaining independent gauge fields are the vierbein, the gravitini and the SU(4) gauge fields. The U(1) gauge field $a_\mu$ is also present, but as explained before, it is composite and determined by \eqref{eq:amuC}.

At this stage, the remaining gauge symmetries of the system consist of SU(4), U(1), and Q-supersymmetry. The former will be further discussed in the next section. For now, let us note that the Q-supersymmetry transformations do not preserve the K-, D- and S-gauge fixing conditions \eqref{eq:Kgauge}--\eqref{eq:Sgauge}. As a result, they must be modified by suitable compensating transformations. The resulting redefined supersymmetry variations $\delta_Q^{(\text{P})}$ are those of the Poincaré theory and they take the form
\begin{equation}
\delta_Q^{(\text{P})}(\epsilon_i)=\,\delta_Q(\epsilon_i)+\delta_K(\Lambda_a)+\delta_S(\eta_i)\,,\label{eq:PSUSY}
\end{equation}
with composite parameters
\begin{align}
\Lambda_a=&-\frac12 \bar\epsilon^i\phi_{a\,i}+\frac12\bar\psi_a^i\eta_i+\text{h.c.}\,,\\
\eta_i=&-\frac{\kappa^2}{6\phi^*_+}\gamma^{ab}\epsilon^j\,\varphi_{ij}^I\left( F_{ ab}^{J}+\phi_+\,T_{ab}^{kl}\,\varphi_{kl}^J\right)\,\eta_{IJ}-\frac{2\kappa^2}{3}\gamma^a\epsilon_k\,\varphi^I_{ij}\,D_a\varphi^{Jjk}\eta_{IJ}\nonumber \\
&+\frac{\kappa^2}{3}\epsilon^{k}E^{jl}\,\varphi^{I}_{ij}\varphi^{J}_{lk}\,\eta_{IJ}+\text{fermions}\,.
\end{align}

\subsubsection{Elimination of the auxiliary fields}
\label{sec:ElAux}

We now focus on the elimination of the Weyl multiplet fields $D^{ij}{}_{kl}\,,\chi^{ij}{}_k\,,T_{ab}{}^{ij}$ and $E_{ij}$. The first two appear linearly in \eqref{eq:Lvm} and therefore play the role of Lagrange multipliers. As a consequence, they drop out of the Lagrangian when the constraints they impose are substituted. These are constraints on the following SU(4) projections
 \begin{align}
[\varphi^{Iij}\varphi_{kl}^J\,\eta_{IJ}]_{\mathbf{20}^\prime}&=0\,,\label{eq:cons20p}\\
[ \varphi^{Iij}\psi^{J}_{k}\,\eta_{IJ}]_{\mathbf{20}}&=\,0\,.\label{eq:cons15}
 \end{align}
After using the gauge fixing conditions \eqref{eq:Dgauge} and \eqref{eq:Sgauge}, they reduce to\footnote{The pseudo-reality condition on $\varphi^{ij I}$ automatically implies $\left[\varphi^{I}_{ij}\varphi^{Jkl}\eta_{IJ}\right]_{\textbf{15}}=0$.}
 \begin{align}
 \varphi^{Iij}\varphi_{kl}^J\,\eta_{IJ}+\frac{\delta_{[k}^i\delta_{l]}^j}{\kappa^2}&=\,0\,,\label{eq:phi20}\\
 \varphi^{Iij}\psi^{J}_{k}\,\eta_{IJ}&=\,0\,,\label{eq:chieom}
 \end{align}
where the first equation can be solved for 21 out of the 36 scalars $\varphi^I_{ij}$.\footnote{For $n_V=0$ and in the gauge \eqref{eq:Dgauge}, choosing all the eigenvalues of $\eta_{IJ}$ to be -1 is required to solve equation \eqref{eq:phi20}.} The fields $T_{ab}{}^{ij}$ and $E_{ij}$ appear quadratically in the Lagrangian and can be integrated out using their own field equations 
\begin{align}
T_{ab \,ij}&=\,\frac{\kappa^2}{\phi_+^*}F_{ab}^{I\,+}\,\varphi_{ij}^J\,\eta_{IJ}+\text{fermions}\,,\label{eq:Teom}\\
E_{ij}&=0+\textrm{fermions}\,,\label{eq:Eeom}
\end{align}
where we have used \eqref{eq:phi20} in writing the first equation. Similarly, the SU(4) gauge field $V_\mu{}^i{}_j$, which only appears inside the covariant derivatives in the Lagrangian \eqref{eq:Lvm}, can be expressed in terms of the other fields by using its own equation of motion,
\begin{equation}
V_\mu{}^i{}_j=\frac{\kappa^2}{2}\eta_{IJ}\left(\varphi^{I\,ik}\partial_\mu\varphi_{jk}^J-\varphi_{jk}^I\partial_\mu\varphi^{J\,ik}\right)-\text{trace}+\text{fermions}\,,\label{eq:Veom}
\end{equation}
where the trace is on the ${}^i{}_j$ indices. Note that the field equation \eqref{eq:chieom} is not invariant under Q-supersymmetry. Instead, it transforms into the set of equations \eqref{eq:phi20}--\eqref{eq:Veom}. To ensure the supersymmetry of the resulting dynamics, it is therefore necessary to impose the complete set of field equations. We also emphasize that, in contrast to the gauge-fixing conditions \eqref{eq:Kgauge}--\eqref{eq:Sgauge}, the field equations will be modified by the inclusion of the higher-derivative deformation introduced in Section \ref{sec:incl-count}. The procedure for eliminating the fields will then become more intricate.

The two-derivative $N=4$ supergravity Lagrangian in the Poincaré frame is recovered by substituting \eqref{eq:phi20}--\eqref{eq:Veom} in the Lagrangian \eqref{eq:Lvm}. This yields
\begin{align}
e^{-1}\mathcal{L}_{2\partial}&=\,-\frac1{4\kappa^2} R-\frac{\phi_-}{4\phi_+}F_{ab}^{I\,+}F^{ab\,J}\,\eta_{IJ}-\frac{\kappa^2}{2|\phi_+|^2}F_{ab}^{I\,+}F^{ab\,J}\varphi_{ij}^K\,\varphi^{ij L}\,\eta_{IK}\eta_{JL} -\frac{1}{2\kappa^2}P_a\bar P^a \nonumber \\
&\quad+\frac{1}{4}\varphi^{I}_{ij}\,\mathscr{D}^2\varphi^{J}{}^{ij}\,\eta_{IJ}+\text{fermions}+\text{h.c}\,.\label{eq:Lvm2}
\end{align}
The procedure used to eliminate the auxiliary fields ensures that the above Lagrangian is invariant under the Poincaré supersymmetry transformations \eqref{eq:PSUSY}. It is also manifestly invariant under local $\text{SU}(4) \times \text{U}(1)$ transformations, as the covariant derivative $\mathscr{D}_\mu$ still includes the associated gauge fields. However, these gauge fields are now both composite, with their expressions given respectively by \eqref{eq:Veom} and \eqref{eq:amuC}. In addition to the local symmetries, the above Lagrangian is invariant under rigid $\text{SO}(6)$ rotations, while the rigid $\text{SU}(1,1)$ symmetry is realized on-shell, mixing the field equations for the vectors with the Bianchi identities.

Let us finally comment on a specificity of the $n_V=0$ case. As we have seen above, the field equation \eqref{eq:cons20p} and the D-gauge condition \eqref{eq:Dgauge} are used to eliminate (20+1) out of the 36 scalar fields $\varphi^I_{ij}$. These equations are invariant under local $\text{SU}(4)$ transformations, which can in turn be employed to fix the remaining 15 scalars to constant values. After fixing the $\text{SU}(4)$ gauge, all the fields $\varphi^I_{ij}$ thus become constant. As a result, the expression \eqref{eq:Veom} for $V_\mu{}^i{}_j$ becomes purely fermionic, and the fermionic constraint \eqref{eq:chieom} implies that $\psi^I_i = 0$. Moreover, contracting \eqref{eq:phi20} with an arbitrary antisymmetric tensor $B_{ij}$ gives $B_{kl}=-\kappa^2\,\big(B_{ij}\,\varphi^{Iij}\,\eta_{IJ}\big)\,\varphi^J_{kl}$. Since $I$ takes six values, the tensors $\varphi^J_{kl}$ therefore form a basis of the six-dimensional space of antisymmetric tensors. Choosing $B_{ij}=\varphi^K_{ij}$ and using the uniqueness of the expansion on this basis, we find, independently of the gauge choice,
\begin{equation}
\varphi_{ij}^I\,\varphi^{ij J}=-\frac{\eta^{IJ}}{\kappa^2}\,.\label{eq:cstsacalars}
\end{equation}
The two-derivative Lagrangian \eqref{eq:Lvm2} then reduces to
\begin{align}
\kappa^2e^{-1}\mathcal{L}_{2\partial}&=\,-\frac1{4} R+\frac{\phi_-^*}{4\phi_+^*}\,F_{ab}^{I\,+}F^{ab\,J}\,\eta_{IJ} -\frac{1}{2}P_a\bar P^a+\text{fermions}+\text{h.c.}\,,\label{eq:Lvm2g}
\end{align}
where we have rescaled $A^I_\mu \rightarrow A^I_\mu / \kappa$ and where the fermionic terms, which are not displayed explicitly, only involve the gravitini $\psi_\mu^i$ and the spin-1/2 fields $\Lambda_i$. Here we also have used that \eqref{SU11constraint} implies
\begin{equation}
\frac{\phi_-}{\phi_+}+\frac{\phi_-^*}{\phi_+^*}=\frac{2}{|\phi_+|^2}\,.\label{eq:phiratio}
\end{equation}
It follows that the gauge kinetic matrix is $-\eta_{IJ}/|\phi_+|^2$, which is positive definite.

\section{Higher-derivative deformation}
\label{sec:incl-count}
We now turn to the construction of a class of supersymmetric higher-derivative deformations of the pure $N=4$ supergravity Lagrangian \eqref{eq:Lvm2g}. We start from the following higher-derivative Lagrangian in the superconformal frame
\begin{equation}
\mathcal{L}_{\text{HD}} = \mathcal{L}_\text{V} + \lambda\,\mathcal{L}_{\text{CSG}}\,,\label{eq:defsetup}
\end{equation}
where $\lambda$ is a dimensionless parameter that keeps track of the perturbative treatment of the deformation $\mathcal{L}_{\text{CSG}}$. However, as will become apparent later, the relevant dimensionful parameter controlling the derivative expansion in the Poincaré theory is Einstein’s constant $\kappa^2$. The deformation $\mathcal{L}_{\text{CSG}}$ is the $N=4$ conformal supergravity Lagrangian constructed in \cite{Ciceri:2015qpa, Butter:2016mtk, Butter:2019edc}. In particular, it is the only $N=4$ invariant that depends exclusively on the fields of the Weyl multiplet. Its bosonic part is given by
\begin{align}
  \label{eq:BosLag}
e^{-1}\mathcal{L}_{\text{CSG}} = \mathcal{H}\, &\Big[\,
	\tfrac{1}{2}\, {R(M)}^{a b c d}\, R(M)^-_{a b c d}
	+ {R(V)}^{a b}{}^{i}{}_{j} \,R(V)^-_{a b}{}^{j}{}_{i}
	+ \tfrac{1}{8}\, {D}^{i j}{}_{k l} \,{D}^{k l}{}_{i j}
	+ \tfrac{1}{4}\, {E}_{i j} \,D^2 E^{i j}\,
	\nonumber\\[1mm]
	&- 4\, {T}_{a b}{\!}^{i j} {D}^{a}{D}_{c}\,{T}^{cb}{\!}_{i j} - \tfrac{1}{6}\,{P}^{a} {\bar P}_{a} \,{E}_{i j}\,{E}^{i j}- 8\, {P}_{a} \,{\bar P}^{c}\, {T}^{a b}{\!}_{i j} \,{T}_{b c}{\!}^{i j} - {\bar P}^{a} {D}_{a}{D}_{b}{P}^{b} 
	\nonumber\\[2mm]
        &  + P^2 \bar P^2 + \tfrac{1}{3} (P^a \bar P_a)^2
        - \tfrac{1}{16}\, {E}_{i j} \,{E}^{j k} \,{E}_{k l} \,{E}^{li}
         + \tfrac{1}{48}\, [{E}_{i j}\, {E}^{i j}]^2
        \nonumber\\[2mm]
        & + {T}^{ab}{\!}_{i j}\, {T}_{a b\, k l}\, {T}^{c d\,i j} \,{T}_{c d}{}^{k l} - {T}^{ab}{\!}_{i j}\,{T}_{c d}{\!}^{jk}\, {T}_{a b\, k l}\,{T}^{c d\,l i}
        - \tfrac{1}{2}\, {E}^{i j} \,{T}^{a b\,k l}\, {R(V)}_{a b}{\!}^{m}{}_{i}\, {\varepsilon}_{j k l m} 
	\nonumber\\[2mm]
        & + \tfrac{1}{2}\, {E}_{i j}\, {T}^{ab}{}_{k l}\,
                {R(V)}_{a b}{\!}^{i}{}_{m} \,{\varepsilon}^{j k l m} - \tfrac{1}{16}\, {E}_{i j} {E}_{k l} \,{T}^{a b}{\!}_{m n}\,
        {T}_{a b \,p q}\,
        {\varepsilon}^{i k m n}\, {\varepsilon}^{j l p q} \nonumber\\[2mm]
        & - \tfrac{1}{16}\, {E}^{i j} {E}^{k l} \,{T}^{a b\,m n} \,{T}_{a b}{}^{p q} \,{\varepsilon}_{i k m n} \,{\varepsilon}_{j l p q} - 2 \,{T}^{a b\,i j}\,\big( {P}_{[a} {D}_{c]}{{T}_{b}{}^{c\,k l}}
        +\tfrac16\,{P}^{c} {D}_{c}{{T}_{a b}{}^{k l}}\big)\,{\varepsilon}_{i j k l} \nonumber\\[2mm]
        & -\tfrac23\,{T}^{a b\,i j}\,{T}_{a
          b}{}^{k l} {D}_{c}{{P}^{c}}  {\varepsilon}_{i j k l}
	- 2 \,{T}^{a b}{\!}_{i j} \,\big({\bar P}_{[a} {D}_{c]}{T}_{b}{}^{c}{}_{ k l}
        -\tfrac12\, {\bar P}^{c} {D}_{c}{{T}_{a b \,k l}}\big)\,
        {\varepsilon}^{i j k l}   
        \,	\Big] \nonumber\\[1mm]
        + \mathcal{D}{\mathcal{H}} \,  &\Big[\,
	 \tfrac{1}{4}\, {T}_{a b}{}^{i j}\, {T}_{c d}{}^{k l} {R(M)}^{a b c d} \,{\varepsilon}_{i j k l}-\tfrac{1}{8}\, {D}^{i j}{}_{k l} \,\big(\,{T}^{a b\,m n} 
        \,{T}_{a b}{}^{k l}\, {\varepsilon}_{i j m n}
        - \tfrac{1}{2}\, {E}_{i m}\, {E}_{j n}\, {\varepsilon}^{k l m n}\,\big)
	\nonumber\\[1mm]
        & +{T}^{a b\,i j} \,{T}_{a}{}^{c\,k l} \,{R(V)}_{b c}{\!}^{m}{}_{k} \,{\varepsilon}_{i j l m}
	- \tfrac{1}{24}\, {E}_{i j} \,{E}^{i j} \,{T}^{a b\,k l}\, 
        {T}_{a b}{}^{m n}\, {\varepsilon}_{k l m n}	\nonumber\\[1mm] 
        & +{E}_{i j} \,{T}^{a b\,i k} \,{R(V)}_{a b}{\!}^{j}{}_{k} - \tfrac{1}{6}\, {E}^{i j} \,{T}_{a b}{}^{k l}\, {T}^{a c\,m n} \,{T}^b{}_{c}{}^{p q} \,{\varepsilon}_{i k l m} \,{\varepsilon}_{j p q n}\,\,
        \Big]	\nonumber\\[1mm]
        + {\mathcal{D}}^2\mathcal{H}\, & \Big[ \tfrac{1}{6}\,
        {E}_{i j} \,{T}_{a b}{}^{i k} \,{T}^{a c \, jl}\,
        {T}^{b}{}_{c}{}^{m n} \,{\varepsilon}_{k l m n} + \tfrac{1}{384}\, {E}_{i j} \,{E}_{k l}
        \,{E}_{m n} \,{E}_{p q} \,{\varepsilon}^{i k m p}\,
        {\varepsilon}^{j l n q}
	\nonumber\\[1mm]
        & -
        \tfrac{1}{8}\, {E}_{i j} \,{E}_{k l} \,{T}_{a b}{}^{i k}
        \,{T}^{a b \, j l} + \tfrac{1}{32}\,{T}^{a b \, i
          j}\,{T}^{c d \, p q}\, {T}_{a b}{}^{m n} \,{T}_{c d}{}^{k
          l}\, {\varepsilon}_{i j k l} \,{\varepsilon}_{m n p q}\nonumber\\[1mm]
        &
        -\tfrac{1}{64}\,{T}^{a b \, i j}\,{T}^{c d \, p q}\, {T}_{a
          b}{}^{k l} \,{T}_{c d}{}^{m n} \, {\varepsilon}_{i j k l}
        \,{\varepsilon}_{m n p q} \, \Big]
	\nonumber\\
         + 2 \,\mathcal{H} \,&e_a{}^\mu 
    f_\mu{}^c\,\eta_{cb} \, \Big[\,
	 {P}^{a} \,{\bar P}^{b}  - P^d\, \bar P_d \, \eta^{a b}\,
	\Big]+\text{h.c}\,,
\end{align}
where $R(M)_{\mu\nu}{}^{cd}$ and $R(V)_{\mu\nu}{}^i{}_j$ denote the supercovariant curvatures associated to the local Lorentz and SU(4) symmetry. Their expressions are given in \eqref{eq:N4curv} and \eqref{eq:RVdef}. The holomorphic function $\mathcal{H}(\phi_\alpha)$ is homogeneous of degree zero in the coset scalars and characterizes the most general class of $N=4$ conformal supergravity actions. It therefore obeys
\begin{equation}
\bar{\mathcal D} {\mathcal H}=0\,,\;\;\;\;\mathcal D^0\mathcal H=0\,,
\end{equation}
where the coset derivatives that act on the scalars are defined as
\begin{align}
\mathcal{D}&=-\varepsilon_{\alpha\beta}\phi^{\alpha}\frac{\partial}{\partial \phi_{\beta}}\,,\;\;\;\;\;\bar{\mathcal{D}}=\varepsilon^{\alpha\beta}\phi_{\alpha}\frac{\partial}{\partial \phi^{\beta}}\,, \label{eq:cosetder}\\
\mathcal{D}^{0}&=\phi^{\alpha}\frac{\partial}{\partial\phi^{\alpha}}-\phi_{\alpha}\frac{\partial}{\partial\phi_{\alpha}}\;,
\end{align}
with $\bar{\mathcal D}:= (\mathcal D)^*$. The latter satisfy the $\mathfrak{su}(1,1)$ algebra,
\begin{align}
\left[\mathcal{D}^{0}, \mathcal{D}\right]=2\mathcal{D}\,, \;\;\; \left[\mathcal{D}^{0}, \bar{\mathcal{D}}\right]=-2\bar{\mathcal{D}}\,, \;\;\; \left[\mathcal{D}, \bar{\mathcal{D}}\right]=\mathcal{D}^{0}\,.
\end{align}
We will also use the notation $\bar{\mathcal H}:=\mathcal H^*$, such that $\mathcal D\bar{\mathcal H}=0$.

We now revisit the transition to the Poincaré frame described in Section~\ref{sec:vmaction}, this time starting from the deformed superconformal setup \eqref{eq:defsetup}. The essential observation is that, since $\mathcal{L}_{\text{CSG}}$ depends only on the fields of the off-shell Weyl multiplet, the supersymmetry variations of the vector and Weyl multiplet fields are unaffected by the deformation. As a consequence, the Lagrangian \eqref{eq:defsetup} is supersymmetric without further modification, and the K-, D- and S-gauge conditions \eqref{eq:Kgauge}--\eqref{eq:Sgauge} remain invariant under the Q-supersymmetry variations \eqref{eq:PSUSY} also in the presence of the deformation. After imposing these gauge conditions, we are left, as in Section~\ref{sec:ElAux}, with the elimination of the auxiliary fields through a subset of the field equations. Since the deformation $\mathcal{L}_{\text{CSG}}$ introduces higher-order interactions among the auxiliary fields, these equations can no longer be solved in closed form, but only iteratively, order by order in the deformation parameter $\lambda$. Below we describe how the iteration can be carried out to arbitrary order in $\lambda$, and we present the resulting Poincaré frame Lagrangian explicitly to first order in $\lambda$, where it contains at most four derivatives. As before, we restrict ourselves to the bosonic sector for simplicity. Supersymmetry of the full Poincaré Lagrangian is nevertheless ensured by the iterative method and the original off-shell nature of the construction.

We start by listing the relevant field equations that are obtained from the deformed Lagrangian \eqref{eq:defsetup}. By varying with respect to $D^{ij}{}_{kl}$, one finds 
\begin{align}
\varphi^{ijI}\varphi^J_{kl}\,\eta_{IJ}=-\frac{1}{\kappa^2}\delta^{i}_{[k}\delta^{j}_{l]}+\lambda \,\mathbb D^{ij}{}_{kl}\,,\label{eq:intc1}
\end{align}
where, as in \eqref{eq:phi20}, we have used the D-gauge fixing condition \eqref{eq:Dgauge} in spelling out the projection on the $\mathbf{20}^\prime$ explicitly. We have also defined
\begin{align}
\mathbb D^{ij}{}_{kl}:=-\mathcal{H}\,D^{ij}{}_{kl}+\frac12 \,\mathcal{DH}\Big[T^{ab\,mn}T_{ab}{}^{ij}\varepsilon_{klmn}-\frac12E_{km}E_{ln}\varepsilon^{ijmn}\Big]_{\mathbf{20}^\prime}+\text{h.c}\,. \label{Xdef}
\end{align}
Varying with respect to $E_{ij}$ and $T_{ab}^{ij}$ leads to
\begin{align}
E^{ij}&=\lambda\,\kappa^2 \,\mathbb E^{ij}\,,\label{eq:Eeomd}\\
T_{ab\,ij}&=\frac{\kappa^2}{\phi_+^{*}}F^{I\,+}_{ab}\varphi^{J}_{ij}\,\eta_{IJ}+\lambda\,\kappa^2 \,T_{abkl}\,\mathbb D^{kl}{}_{ij}+\frac{\lambda\,\kappa^2 }{2}\frac{\phi_+}{\phi_+^*}\varepsilon_{ijkl}\,\mathbb T^{kl\,+}_{ab}\;. \label{eq:Teom1}
\end{align}
where we defined
\begin{align}
\mathbb{E}^{ij}:=&-(\mathcal{H}+\mathcal{\bar H})\Big(D^2 E^{ij}-\frac23 P^a\bar P_aE^{ij}-\frac12E^{ki}E^{jl}E_{lk}+\frac16E^{ij}E_{kl}\,E^{kl}\nonumber\\[1mm]
&\;\;\;\;\;\;\;\;\;\;\;\;\;\;\;\;\;\;\;\;\;-2\,T^{ab}{}_{kl}R(V)_{ab}{}^{(i}{}_{m}\,\varepsilon^{j)klm}-\frac12 E_{kl}T^{ab}{}_{mn}T_{ab\,pq}\,\varepsilon^{ikmn}\varepsilon^{jlpq}\Big)\nonumber\\[1mm]
&-\mathcal{DH}\Big(4\,T^{ab\,(ik}R(V)_{ab}{}^{j)}{}_k+\frac12D^{(ik}{}_{mn}\,E_{kp}\,\varepsilon^{mnj)p}\Big)\nonumber \\[1mm]
&+\frac{1}{6}E^{ij}\Big(\mathcal{DH}\,T^{ab\,kl}T_{ab}{}^{mn}\varepsilon_{mnkl}+\text{h.c}\Big)\nonumber \\[1mm]
& -\,\bar{\mathcal{D}}\mathcal{\bar H}\Big(2\,P^aD_aE^{ij}+D^aP_a E^{ij}+\frac{1}{3}T_{ab\,kl}\,T^{ac}{}_{mn}T^b{}_{c\,pq}\varepsilon^{iklm}\,\varepsilon^{jpqn}-P_aP^aE^{ij}\Big)\nonumber\\[1mm]
&-\mathcal{D}^2\mathcal{H}\Big(\frac23T_{ab}{}^{ik}T^{ac\,mn}T^b{}_{c}{}^{pq}\varepsilon_{klmn}-E_{kl}\,T_{ab}{}^{ik}T^{ab\,jl}+\frac{1}{24}E_{kl}E_{mn}E_{pq}\varepsilon^{ikmp}\varepsilon^{jlnq}\Big)\,, \label{eq:Eeom1}
\end{align}
as well as 
\begin{align}\label{mathcal_M_def}
\mathbb T_{ab}^{ij}:=\left(\mathcal{H}+\bar{\mathcal{H}}\right)&\Big(-4\,D_{a}D_{c}T^{c}{}_{b}{}^{ij}+8P_{a}\bar{P}_{c}T^{c}{}_{b}{}^{ij}+2T_{cd}^{ij} T^{cd\,kl}T_{abkl}-2T_{cd}^{ik} T^{cd\,jl}T_{abkl}\nonumber\\[1mm]
&+\frac{1}{2}E_{km}R(V)_{ab}{}^{m}{}_{l}\varepsilon^{ijkl}-\frac{1}{8}E_{kp}E_{lq}T_{abmn}\varepsilon^{ijkl}\varepsilon^{mnpq}-4\bar{P}_{[a}D_{c]}T_{b}{}^{c}{}_{kl}\varepsilon^{ijkl}\nonumber\\[1mm]
& -D^{c}\bar{P}_{c}T_{abkl}\varepsilon^{ijkl}\Big)\nonumber\\[1mm]
-\mathcal{D}\mathcal{H}&\,\Big(4\,D_{a}\bar{P}_{c}\,T^{c}{}_{b}{}^{ij}+4\bar{P}_{c}D_{a}T^{c}{}_{b}{}^{ij}+4\bar{P}_{a}D_{c}T^{c}{}_{b}{}^{ij}+\bar{P}_c\,\bar{P}^c\,T_{abkl}\varepsilon^{ijkl}\Big)\nonumber\\[1mm]
+\bar{\mathcal{D}}\bar{\mathcal{H}}&\,\Big(\frac{1}{3}\bar{P}_c\, P^c \,T_{abkl}\varepsilon^{ijkl}-2\bar{P}_{[a}\bar{P}_{c]}T_{b}{}^{c}{}_{kl}\varepsilon^{ijkl}+\frac{1}{2}R(M)_{abcd}T^{cd}{}_{kl}\varepsilon^{ijkl}\nonumber\\[1mm]
&-E^{ik}R(V)_{ab}{}^{j}{}_{k}-\frac{1}{4}D^{ij}{}_{kl}T_{abmn}\varepsilon^{klmn}-2T_{a}{}^{c}{}_{kl}R(V)_{bc}{}^{k}{}_{m}\varepsilon^{ijlm}\nonumber\\[1mm]
&-\frac{1}{12}E_{mn}E^{mn}T_{abkl}\varepsilon^{ijkl}-\frac{1}{2}E_{kl}T_{a}{}^{c}{}_{mn}T_{bcpq}\varepsilon^{ijkm}\varepsilon^{pqln}\Big) \nonumber\\[1mm]
-\mathcal{D}^2 \mathcal{H}&\,\Big(4\bar{P}_{a}\bar{P}_{c}T^{c}{}_{b}{}^{ij}\Big)\nonumber \\[1mm]
+\bar{\mathcal{D}}^{2}\bar{\mathcal{H}}&\,\Big(\frac{1}{2}E^{mn}T_{a}{}^{c}{}_{mk}T_{bcnl}\varepsilon^{ijkl}+\frac{1}{8}T_{cd\,pq} T^{cd}{}_{kl}T_{abmn}\varepsilon^{ijkl}\varepsilon^{pqmn}\nonumber\\[1mm]
&-\frac{1}{4}E^{ik}E^{jl}T_{abkl} -\frac{1}{16}T_{cd\,pq} T^{cd}{}_{mn}T_{abkl}\varepsilon^{ijkl}\varepsilon^{pqmn}\Big)\,.
\end{align}
Note that in deriving \eqref{eq:Teom1}, we have made use of the field equation \eqref{eq:intc1} to isolate $T_{ab\,ij}$ on the left hand side. Finally, the variation with respect to the SU(4) connection $V_{\mu}{}^{i}{}_{j}$ leads to
\begin{align}
V_{\mu}{}^{i}{}_{j}&=\frac{\kappa^2}{2}\varphi^{Iik}\overleftrightarrow{\partial_{\mu}}\varphi^{J}_{jk}\,\eta_{IJ}-\lambda\,\kappa^2 \,\mathbb D^{ik}{}_{jl}V_{\mu}{}^{l}{}_{k} -\frac{\lambda\,\kappa^2}{2}\mathbb V_{\mu}{}^{i}{}_{j}\label{Veom}
\end{align}
where we used the notation $\varphi^\prime \overleftrightarrow{\partial}\varphi:=\varphi^\prime\,\partial\,\varphi-\varphi\,\partial\,\varphi^\prime$. We also defined
\begin{align}\label{mathbbVdef}
\mathbb V_a{}^i{}_j:=&\,\mathcal H\Big[\,2D^bR(V)_{ab}{}^i{}_j+\tfrac12 E^{ik}\,\overleftrightarrow{D}_{a}E_{jk}-8\,T_{ab}{}^{ik}\,\overleftrightarrow{D}_cT^{cb}{}_{jk}-4\,P^{c}T^{im}{}_{[a}{}^{b}T_{c]b}{}^{kl}\varepsilon_{kljm}\nonumber \\[1.5mm]
&\;\;\;\;\;\;\;+4\,\bar{P}^{c}T_{jm}{}_{[a}{}^{b}T_{c]b}{}_{kl}\varepsilon^{klim}+\tfrac23\,P_a\,T_{bc}{}^{kl} T^{bc\,im}\varepsilon_{kljm}+2\,\bar{P}_a\,T_{bc\,kl} T^{bc}{}_{jm}\varepsilon^{klim}\nonumber \\[1.5mm]
&\;\;\;\;\;\;\; +D^b\big(\,E^{im}\,T_{ba}{}^{kl}\varepsilon_{mklj}-E_{jm}\,T_{ba}{}_{kl}\varepsilon^{mkli}\big)\Big] \nonumber\\[1mm]
&+\mathcal{D}\mathcal H\,\Big[4\,\bar P^b\,R(V)_{ab}^{-\,i}{}_j+\tfrac12\,\bar P_a\,E_{jk}\,E^{ik}+8\,\bar P_c\,T_{ab\,jk}\,T^{cb}{}^{ik}+\,\bar{P}^{b}\,E^{im}\,T_{ba}{}^{kl}\varepsilon_{mklj}\nonumber\\
&\;\;\;\;\;\;\;\;\;\;\;\;\;\;-\bar{P}^{b}\,E_{jm}\,T_{ba}{}_{kl}\varepsilon^{mkli}-2D^b\big(E_{jk}\,T_{ba}{}^{ki}-\,T_{c[b}{}^{kl}\,T_{a]}{}^{c}{}^{im}\,\varepsilon_{klmj}\big)\Big]\nonumber \\
&-2\mathcal{D}^2\mathcal H\,\bar{P}^{b}\Big[\,E_{jk}\,T_{ba}{}^{ki}-\,T_{c[b}{}^{kl}\,T_{a]}{}^{c}{}^{im}\,\varepsilon_{klmj}\Big]-\text{trace}-\text{h.c.}\,
\end{align}

At this stage we still lack an equation that determines the field $D^{ij}{}_{kl}$. This issue did not arise in the previous section since, in the absence of the higher-derivative deformation, $D^{ij}{}_{kl}$ appears as a Lagrange multiplier and drops out of the Lagrangian once the associated constraint \eqref{eq:cons20p} is imposed. The deformation \eqref{eq:BosLag}, however, contains a term quadratic in $D^{ij}{}_{kl}$, so that this mechanism no longer operates. To eliminate the field, we must instead resort to the field equations obtained by varying the Lagrangian with respect to the vector multiplets scalars $\varphi^I_{ij}$.\footnote{Only the components along the compensating directions, projected onto the $\mathbf{20}^\prime$, will be used, so the physical scalar equations are never imposed.} The latter reads
\begin{align}
D^2&\varphi_{ij}^I+\frac12 \varphi^I_{kl}\,D^{kl}{}_{ij}-\frac{1}{12}\varphi_{ij}^I\big(E^{kl}E_{kl}-4\bar P_a P^a\big)\nonumber\\
&-\big(\frac{1}{
\phi_+}F_{ab}^{I\,+}+\frac{\phi_+^*}{\phi_+} T_{ab\,kl}\,\varphi^{I\,kl}+\text{h.c.}\big)\big(T^{ab}{}_{ij}-\frac12\varepsilon_{ijmn}T^{ab\,mn}\big)=\,0\,.\label{eq:phieom1}
\end{align}
Note that all contributions arise from the undeformed Lagrangian. To extract $D^{pq}{}_{ij}$ we then contract the above equation with $\eta_{IJ}\varphi^{J\,pq}$ and project onto the $\mathbf{20}^\prime$ of $\mathrm{SU}(4)$. This yields
\begin{align}
D^{pq}{}_{ij}=&\,2\,\kappa^2\,[\varphi^{J\,pq}D^2\varphi_{ij}^I\,\eta_{IJ}]_{\mathbf{20}^\prime}+\lambda\,\kappa^2\Big[\mathbb D^{pq}{}_{kl}\,D^{kl}{}_{ij}\Big]_{\mathbf{20}^\prime}+\frac{2\lambda\,\kappa^2}{3}P^{a}\bar{P}_{a}\,\mathbb D^{pq}{}_{ij}\nonumber \\
& -2\lambda\,\kappa^2\Big[\mathbb T^{ab\,pq}\, T_{ab\,ij}+\mathbb T_{ab\,ij}\,T^{ab\,pq}\Big]_{\mathbf{20}^\prime}-\frac{\lambda^3\,\kappa^6}{6}\mathbb D^{pq}{}_{ij}\,\mathbb E^{kl}\,\mathbb E_{kl}\,. \label{Ddef}
\end{align}
where we have substituted \eqref{eq:intc1}, \eqref{eq:Eeom1}, and \eqref{eq:Teom1}.

The field equations presented above must now be solved perturbatively\footnote{This is in fact a perturbative expansion in $\kappa^2$. This becomes clear after the rescaling \eqref{eq:rescaling}, which ensures that in the field equations \eqref{eq:intc1}--\eqref{Ddef}, all instances of $\lambda$ appear multiplied by $\kappa^2$.}
in $\lambda$, for the combination of scalars $[\varphi^{ijI}\varphi^J_{kl}\,\eta_{IJ}]_{\mathbf{20}^\prime}$ as well as the fields $E^{ij}$, $T_{ab\,ij}$, $V_{a}{}^{i}{}_{j}$ and $D^{ij}{}_{kl}$. For brevity, we denote these various auxiliary fields collectively by $\Phi$. The general solution then takes the form of 
\begin{align}
\Phi=\sum_{n=0}^\infty \lambda^n\,\Phi^{(n)}\,,\label{eq:solhd}
\end{align}
where each $\Phi^{(n)}$ is expressed purely in terms of the Poincaré fields. This is a derivative expansion since $\Phi^{(n)}$ always contains two more derivatives compared to $\Phi^{(n-1)}$. Note that the number of derivatives in $\Phi^{(0)}$ depends on the specific field that $\Phi$ represents. Also note that for $n>0$, $\Phi^{(n)}$ depends on the holomorphic function $\mathcal H(\phi_\alpha)$. 

The higher-derivative $N=4$ Lagrangian in the Poincaré frame, denoted below $\mathcal L_{\text{PHD}}$, is obtained by substituting the solution \eqref{eq:solhd} into the Lagrangian \eqref{eq:defsetup},
\begin{align}
\mathcal L_{\text{PHD}}:=\mathcal L_{\text{HD}}\big[\Phi]\,,\label{eq:PHDdef}
\end{align}
and therefore involves an infinite number of higher-derivative terms. We emphasize that this procedure yields the bosonic part of a supersymmetric Lagrangian that depends on the holomorphic function $\mathcal H(\phi_\alpha)$, and that the corresponding supersymmetry transformations are obtained by substituting \eqref{eq:solhd} into the variations \eqref{eq:PSUSY}. In this paper, we only aim to present the explicit expression of the Poincaré Lagrangian \eqref{eq:PHDdef} up to four derivatives. This corresponds to an expansion to linear order in $\lambda$ and we therefore only need to consider 
\begin{align}
 \mathcal L_{\text{PHD}}&=\mathcal L_\text{V}\big[\Phi^{(0)}+\lambda \,\Phi^{(1)}+\mathcal O(\lambda^2)\big]+\lambda \,\mathcal L_{\text{CSG}}\big[\Phi^{(0)}+\lambda \,\Phi^{(1)}+\mathcal O(\lambda^2)\big]\nonumber \\[1mm]
&= \mathcal L_{\text V}\big[\Phi^{(0)}\big]+\lambda\,\frac{\delta \mathcal L_{\text V}}{\delta \Phi}\big[\Phi^{(0)}\big]\cdot\Phi^1+\lambda\,\mathcal L_{\text{CSG}}\big[\Phi^{(0)}\big]+\mathcal O(\lambda^2)\nonumber\\[1mm]
&=\mathcal L_{\text V}\big[\Phi^{(0)}\big]+\lambda\,\mathcal L_{\text{CSG}}\big[\Phi^{(0)}\big]+\mathcal O(\lambda^2)\,.\label{eq:4derdef}
\end{align}
The second term of the second line vanishes since $\Phi^{(0)}$ is a solution to the field equation $\frac{\delta\mathcal{L}_\text{V}}{\delta\Phi}=0$. As a result, the leading order solutions for the auxiliary fields $\Phi$ are sufficient to spell out the Poincar{\'e} Lagrangian up to four derivatives. Note that, in general, to obtain the Lagrangian up to $2n$ derivatives, one must expand it through order $\lambda^{n-1}$, which only requires the solutions $\Phi^{(k)}$ with $k\leq (n-1)/2$.

The leading-order solutions for $E^{ij}$, $T_{ab}^{ij}$, $V_\mu{}^i{}_j$, and $D^{ij}{}_{kl}$ straightforwardly follow from the field equations presented above. They involve the vector multiplet scalars $\varphi_{ij}^{I}$ which must solve the constraint \eqref{eq:intc1}, and therefore require a more subtle treatment. We assume that they also admit an expansion in $\lambda$, such that
\begin{align}
\varphi_{ij}^I=\sum_{n=0}^\infty\lambda^n\varphi_{ij}^{I(n)}\,.
\end{align}
As explained in Appendix \ref{app:Deom}, the equation \eqref{eq:intc1} can be used to systematically determine the $\varphi_{ij}^{I(n)}$ order by order in terms of the leading order solution $\varphi_{ij}^{I(0)}$. The latter must then satisfy
\begin{align}
\varphi^{ijI(0)}\varphi^{J(0)}_{kl}\,\eta_{IJ}=-\frac{1}{\kappa^2}\delta^{i}_{[k}\delta^{j}_{l]}\,.\label{eq:phi0cons}
\end{align}
The current situation then reduces to that discussed at the end of section \ref{sec:ElAux}. The above 21 constraints leave 15 independent scalar fields which can be set to constants by fixing an $\mathrm{SU}(4)$ gauge. Consequently, the field equations \eqref{eq:Eeomd}--\eqref{Ddef} admit the leading-order solutions
\begin{align}
E_{ij}^{(0)}&=0\,,\;\;\;\;\;\;\;\;T_{ab\,ij}^{(0)}=\frac{\kappa^2}{\phi_+^*}F_{ab}^{I\,+}\varphi_{ij}^{J(0)}\eta_{IJ}\,,\\
V_{\mu}{}^{i}{}_j^{(0)}&=0\,,\;\;\;\;\;\;\;\,D^{ij}{}_{kl}^{(0)}=0\,.
\end{align}
Furthermore, since \eqref{eq:phi0cons} has the same form as \eqref{eq:phi20} and $n_V=0$ in this section, the argument leading to \eqref{eq:cstsacalars} applies unchanged, and the constant scalars satisfy
\begin{equation}
\varphi_{ij}^{I(0)}\,\varphi^{ij J(0)}=-\frac{\eta^{IJ}}{\kappa^2}\,.\label{eq:phi0cst}
\end{equation}

Let us finally substitute the above leading-order solutions in the Lagrangian \eqref{eq:4derdef}. After setting $\lambda=1$ and rescaling 
\begin{align}
A_\mu\rightarrow A_\mu/\kappa\,,\;\;\;\;\;\;\;\;\varphi_{ij}^I\rightarrow \varphi_{ij}^I/\kappa\,,\label{eq:rescaling}
\end{align}
the higher-derivative $N=4$ Lagrangian in the Poincaré frame takes the form
\begin{align}
\mathcal{L}_{\text{PHD}}=\mathcal L_{2\partial} +\mathcal L_{4\partial}+\mathcal O(\kappa^2)\,.\label{eq:PLpure}
\end{align}
where Einstein's constant $\kappa^2$ controls the derivative expansion. The expression of the two-derivative Lagrangian $\mathcal L_{2\partial}$ was given in \eqref{eq:Lvm2g} and is proportional to $\kappa^{-2}$. The four-derivative terms $\mathcal L_{4\partial}$ are independent of $\kappa$ and read
\begin{align}
e^{-1}\mathcal L_{4\partial}=\mathcal H \,& \Big[\frac{1}{2}\,C^{abcd}C^{-}_{abcd}-\frac{2}{|\phi_+|^{2}}R^{ab}\,F^{c}{}_{a}^{- I}F^{+ J}_{cb}\eta_{IJ}-{4}\mathscr{D}_{a}\left(\frac{1}{\phi_+}F^{-I}{}^{ab}\right)\mathscr{D}_{c}\left(\frac{1}{\phi_+^{*}}F^{+J}{}^{c}{}_{b}\right)\eta_{IJ}\nonumber \\
& +\mathscr{D}_{a}\bar{P}^{a}\mathscr{D}_{b}P^{b}+2R_{ab}P^{a}\bar{P}^{b}-\frac{2}{3}R P^{a}\bar{P}_{a}+P^2\bar{P}^2+\frac{1}{3}\left(P_{a}\bar{P}^{a}\right)^2\nonumber \\
& -\frac{8}{|\phi_+|^{2}}P^{a}\bar{P}^{b}F_{ac}^{+I}F_{b}{}^{c-J}\eta_{IJ}+\frac{1}{2|\phi_+|^{4}}F^{ab+I} F_{ab}^{+J}F^{cd-K} F_{cd}^{-L}\eta_{IK}\eta_{JL}\nonumber \\
& +\frac{1}{4|\phi_+|^{4}}F^{ab+I} F_{ab}^{+J}F^{cd-K}F_{cd}^{-L}\eta_{IJ}\eta_{KL}+\frac{4}{\phi^2_+}F^{ab-I}P_{[a}\mathscr{D}_{c]}F^{c}{}^{-J}_{b}\eta_{IJ}\nonumber \\
& +\frac{4}{\phi_+^{*2}}F^{ab+I}\bar{P}_{[a}\mathscr{D}_{c]}F^{c}{}^{+J}_{b}\eta_{IJ}-\frac{1}{\phi_+^{2}}F^{ab-I}F_{ab}^{-J}\mathscr{D}_cP^c\eta_{IJ}
\nonumber\\
& -\frac{1}{\phi_+^{*2}}F^{ab+I}F_{ab}^{+J}\mathscr{D}_{c}\bar{P}^{c}\eta_{IJ}\Big]\nonumber\\
+\mathcal D \mathcal H \,&\,\Big[ \frac{1}{2\phi_+^2}F_{ab}^{-I}F_{cd}^{-J}C^{abcd}\eta_{IJ}-4\bar{P}_{a}\frac{F^{ab-I}}{\phi_+}\mathscr{D}_{c}\left(\frac{F^{c}{}^{+J}_{b}}{\phi_+^*}\right)\eta_{IJ}+\bar{P}_{a}\bar{P}^{a}\mathscr{D}_{b}P^{b}\nonumber \\
& +\frac{1}{3\phi_+^{2}}P_{a}\bar{P}^{a}F^{cd-I} F_{cd}^{-J}\eta_{IJ}-\frac{1}{\phi_+^{*2}}\bar{P}_{a}\bar{P}^{a}F^{cd+I} F_{cd}^{+J}\eta_{IJ}\Big]\nonumber\\
+\mathcal D^2 \mathcal H\, &\Big[ \frac{1}{8\phi_+^4}F^{ab-I} F_{ab}^{-J} F^{cd-K} F_{cd}^{-L} \eta_{IK}\eta_{JL}- \frac{1}{16\phi_+^4} F^{ab-I} F_{ab}^{-J} F^{cd-K} F_{cd}^{-L}\eta_{IJ}\eta_{KL}\Big]\nonumber\\[1.5mm]
&+\text{h.c.}\,,\label{eq:purePHD}
\end{align}
up to fermionic terms. We recall that the (-)+ superscripts and subscripts respectively refer to (anti)self-dual projections of generic tensors \eqref{asddef} and to the scalar combinations \eqref{PHIdef}. The leading term involves the square of the Weyl tensor $C_{\mu\nu\rho\sigma}$, which corresponds to the bosonic part of the supercovariant curvature $R(M)_{\mu\nu}{}^{cd}$ given in \eqref{eq:N4curv} (in the gauge $b_\mu=0$). The Ricci tensor and Ricci scalar, $R_{\mu\nu}$
and $R$, also appear in the Lagrangian. They arise from the composite conformal boosts gauge field \eqref{eq:Kgf}. The latter appears when expanding the fully supercovariant derivative $D_\mu$ that was used to write the conformal supergravity Lagrangian. We recall that the bosonic covariant derivative $\mathscr{D}_\mu$ appearing in \eqref{eq:purePHD} is only covariant with respect to Lorentz and U(1) gauge transformations. In writing the above four-derivative terms we have also extracted a total derivative and used that
\begin{align}
    \mathscr D_\mu\phi_{\pm}&=\pm\phi_{\pm}^*P_{\mu}\,,\\
    \mathscr D_\mu\mathcal H&=\bar P_\mu\,\mathcal D \mathcal H\,,
\end{align}
up to fermionic terms. This follows from the definition \eqref{PPA} and \eqref{eq:cosetder} of the current $P_\mu$ and the coset derivative $\mathcal D$, respectively. 

Note finally that the above Lagrangian is invariant under rigid SO(6) transformations but that higher-derivative terms break the SU(1,1) symmetry of the associated field equations for any non-constant holomorphic function $\mathcal H$.

\section{Coupling to vector multiplets}\label{sec:add_vec}
We now present the generalization of the higher-derivative deformations to the case where $N=4$ supergravity is coupled to $n_V$ vector multiplets. The formulation in the superconformal frame now consists of $6+n_V$ vector multiplets coupled to conformal supergravity. The scalars and gaugini carried by the first six vector multiplets still serve as compensators for local dilatations and S-supersymmetry, while the additional $n_V$ vector multiplets carry the new matter fields that end up coupled to the Poincar\'e supergravity. These include $n_V$ abelian vectors and gaugini, but also scalars parametrizing the coset space
\begin{equation}
\frac{\mathrm{SO}(6,n_V)}{\mathrm{SO}(6)\times\mathrm{SO}(n_V)}\,.\label{eq:coset}
\end{equation}
Accordingly, the kinetic terms of these new fields must be chosen with the physical sign from the start in the superconformal frame. Our starting point is then the Lagrangian \eqref{eq:defsetup}, where the two-derivative part is now given by \eqref{eq:Lvm} with $I,J=1,\ldots,6+n_V$ and
\begin{align}
\eta_{IJ}=\text{diag}(\underbrace{-1,\ldots,-1}_{6},\underbrace{+1,\ldots,+1}_{n_V})\,.\label{eq:etamatter}
\end{align}

The gauge-fixing conditions and the iterative elimination of the auxiliary fields described in Sections~\ref{sec:vmaction} and~\ref{sec:incl-count} carry over unchanged, with $\eta_{IJ}$ given by \eqref{eq:etamatter}. The only difference concerns the scalars $\varphi^I_{ij}$. Once the 21 constraints \eqref{eq:phi0cons} are solved and the local $\mathrm{SU}(4)$ symmetry is fixed, $6n_V$ physical scalars remain (see Appendix~\ref{app:Deom}), so that the $\varphi^{I(0)}_{ij}$ can no longer be set to constants. Consequently, $V_\mu{}^i{}_j{}^{(0)}$ and $D^{ij}{}_{kl}{}^{(0)}$ no longer vanish and are obtained from \eqref{Veom} and \eqref{Ddef} by setting $\lambda=0$. The bosonic part of the resulting four-derivative Poincar\'e Lagrangian \eqref{eq:4derdef} depends on these scalars only through the $\mathrm{SU}(4)$-invariant combination $\varphi^{I(0)}_{ij}\varphi^{ijJ(0)}$. This combination is no longer proportional to $\eta^{IJ}$, and we trade it for
\begin{equation}
\mathcal M^{IJ}:=\eta^{IJ}+2\kappa^2\,\varphi^{I(0)}_{ij}\,\varphi^{ijJ(0)}\,.\label{eq:calMdef}
\end{equation}
The shift by $\eta^{IJ}$ ensures that the symmetric scalar matrix $\mathcal M^{IJ}$ is positive definite and satisfies
\begin{equation}
\mathcal M^{IK}\eta_{KL}\mathcal M^{LJ}=\eta^{IJ}\,,\label{eq:calMprop}
\end{equation}
which are the defining properties of the standard parametrization of the coset \eqref{eq:coset}, see \textit{e.g.}~\cite{Schon:2006kz}.\footnote{To see this, note that by \eqref{eq:phi0cons} the $\varphi^{I(0)}_{ij}$ span a six-dimensional subspace of $\mathbb R^{6+n_V}$ on which $\eta_{IJ}$ is negative definite. The last term in \eqref{eq:calMdef} is $-2$ times the projection of $\eta^{IJ}$ onto this subspace, so that $\mathcal M^{IJ}$ is obtained from $\eta^{IJ}$ by flipping the sign of its six negative directions. This relies on the undeformed constraint \eqref{eq:phi0cons}, and \eqref{eq:calMprop} would fail at order $\lambda$ for the full solution $\varphi^I_{ij}$, which satisfies \eqref{eq:intc1} instead.} As a result, $\mathcal M_{IJ}:=\eta_{IK}\,\mathcal M^{KL}\,\eta_{LJ}$ is the inverse of $\mathcal M^{IJ}$. For $n_V=0$, \eqref{eq:phi0cst} gives $\mathcal M^{IJ}=-\eta^{IJ}$.

Following Section~\ref{sec:incl-count}, and using the rescaled fields \eqref{eq:rescaling}, the Poincar\'e Lagrangian again takes the form \eqref{eq:PLpure}. The two-derivative part is now given by
\begin{align}
\kappa^2e^{-1}\mathcal L_{2\partial}=&-\frac14 R-\frac{1}{4|\phi_+|^2}F^{I\,+}_{ab}F^{ab\,J}\mathcal M_{IJ}-\frac{\mathrm i}{4}\,\mathrm{Im}\Big(\frac{\phi_-}{\phi_+}\Big)F^{I\,+}_{ab}F^{ab\,J}\eta_{IJ}\nonumber\\
&-\frac12P_a\bar P^a+\frac{1}{32}\,\mathscr D_a\mathcal M^{IJ}\,\mathscr D^a\mathcal M_{JI}+\text{h.c.}\,.\label{eq:L2dmatter}
\end{align}
The gauge kinetic matrix $\mathcal M_{IJ}/|\phi_+|^2$ is positive definite, while the term proportional to $\eta_{IJ}$ has a purely imaginary coefficient and only contributes a $\theta$-like term. This is the standard bosonic form of the two-derivative Poincar\'e theory coupled to $n_V$ vector multiplets. For $n_V=0$, we have $\mathcal M_{IJ}=-\eta_{IJ}$, and \eqref{eq:phiratio} leads back to \eqref{eq:Lvm2g}.

The four-derivative part of the Lagrangian reads
\begin{align}
e^{-1}\mathcal L_{4\partial}=\mathcal H\,&\Big[\frac12\,C^{abcd}C^-_{abcd}-\frac{1}{|\phi_+|^2}R^{ab}F^{c}{}_a^{-I}F^{+J}_{cb}\,(\eta_{IJ}-\mathcal M_{IJ})\nonumber\\
&-2\,\mathscr D_a\Big(\frac{1}{\phi_+}F^{-I\,ab}\Big)\mathscr D_c\Big(\frac{1}{\phi_+^*}F^{+J\,c}{}_b\Big)(\eta_{IJ}-\mathcal M_{IJ})\nonumber\\
&+\mathscr D_a\bar P^a\mathscr D_bP^b+2R_{ab}P^a\bar P^b-\frac23RP^a\bar P_a+P^2\bar P^2+\frac13\left(P_a\bar P^a\right)^2\nonumber\\
&-\frac{4}{|\phi_+|^2}P^a\bar P^bF^{+I}_{ac}F_b{}^{c-J}(\eta_{IJ}-\mathcal M_{IJ})\nonumber\\
&+\frac{1}{8|\phi_+|^4}F^{ab+I}F^{+J}_{ab}F^{cd-K}F^{-L}_{cd}\,(\eta_{IK}-\mathcal M_{IK})(\eta_{JL}-\mathcal M_{JL})\nonumber\\
&+\frac{1}{16|\phi_+|^4}F^{ab+I}F^{+J}_{ab}F^{cd-K}F^{-L}_{cd}\,(\eta_{IJ}-\mathcal M_{IJ})(\eta_{KL}-\mathcal M_{KL})\nonumber\\
&+\frac{2}{\phi_+^2}F^{ab-I}P_{[a}\mathscr D_{c]}F^{c-J}{}_b\,(\eta_{IJ}-\mathcal M_{IJ})+\frac{2}{\phi_+^{*2}}F^{ab+I}\bar P_{[a}\mathscr D_{c]}F^{c+J}{}_b\,(\eta_{IJ}-\mathcal M_{IJ})\nonumber\\
&
-\frac{1}{2\phi_+^2}F^{ab-I}F^{-J}_{ab}\mathscr D_cP^c\,(\eta_{IJ}-\mathcal M_{IJ})-\frac{1}{2\phi_+^{*2}}F^{ab+I}F^{+J}_{ab}\mathscr D_c\bar P^c\,(\eta_{IJ}-\mathcal M_{IJ})\nonumber\\
&+\frac{2}{\phi_+}F^{-I\,ab}\,\mathscr D_c\Big(\frac{1}{\phi_+^*}F^{+J\,c}{}_b\Big)\mathcal M_{IK}\,\mathscr D_a\mathcal M^K{}_J\nonumber\\
&-\frac{1}{|\phi_+|^2}F^{-I\,ab}F^{+J\,c}{}_b\,(\eta_{IK}-\mathcal M_{IK})\Big(\mathscr D_a\mathscr D_c\mathcal M^K{}_J-\frac12\,\mathscr D_a\mathcal M^K{}_L\,\mathscr D_c\mathcal M^L{}_J\Big)\nonumber\\
&-\frac{1}{\phi_+^2}F^{-I\,ab}F^{-J\,c}{}_b\,(\eta_{IK}-\mathcal M_{IK})\,P_{[a}\mathscr D_{c]}\mathcal M^K{}_J-\frac{1}{\phi_+^{*2}}F^{+I\,ab}F^{+J\,c}{}_b\,(\eta_{IK}-\mathcal M_{IK})\,\bar P_{[a}\mathscr D_{c]}\mathcal M^K{}_J\nonumber\\
&-\frac{1}{32}\,\mathcal M^I{}_J\,\mathscr D_a\mathcal M^J{}_K\,\mathscr D^a\mathcal M^K{}_L\,\mathscr D_b\mathcal M^L{}_M\,\mathscr D^b\mathcal M^M{}_I\nonumber\\
&+\frac{1}{64}\,\mathscr D_a\mathcal M^I{}_J\,\mathscr D_b\mathcal M^J{}_K\,\mathscr D^a\mathcal M^K{}_L\,\mathscr D^b\mathcal M^L{}_I-\frac{1}{768}\big(\mathscr D_a\mathcal M^I{}_J\,\mathscr D^a\mathcal M^J{}_I\big)^2\nonumber\\
&+\frac{\mathrm i}{64}\,\varepsilon^{abcd}\,\mathcal M^I{}_J\,\mathscr D_a\mathcal M^J{}_K\,\mathscr D_b\mathcal M^K{}_L\,\mathscr D_c\mathcal M^L{}_M\,\mathscr D_d\mathcal M^M{}_I\Big]\nonumber\\
+\mathcal D\mathcal H\,&\Big[\frac{1}{4\phi_+^2}F^{-I}_{ab}F^{-J}_{cd}C^{abcd}\,(\eta_{IJ}-\mathcal M_{IJ})-\frac{2}{\phi_+}\bar P_aF^{ab-I}\,\mathscr D_c\Big(\frac{1}{\phi_+^*}F^{c+J}{}_b\Big)(\eta_{IJ}-\mathcal M_{IJ})+\bar P_a\bar P^a\mathscr D_bP^b\nonumber\\
&+\frac{1}{6\phi_+^2}P_a\bar P^aF^{cd-I}F^{-J}_{cd}\,(\eta_{IJ}-\mathcal M_{IJ})-\frac{1}{2\phi_+^{*2}}\bar P_a\bar P^aF^{cd+I}F^{+J}_{cd}\,(\eta_{IJ}-\mathcal M_{IJ})\nonumber\\
&+\frac{1}{4\phi_+^2}F^{-I\,a[b}F^{-J}{}_a{}^{c]}\,(\eta_{IK}-\mathcal M_{IK})\,\mathscr D_b\mathcal M^K{}_L\,\mathscr D_c\mathcal M^L{}_J\nonumber\\
&-\frac{1}{16\phi_+^2}F^{ab-I}F^{-J}_{ab}\,(\eta_{IK}-\mathcal M_{IK})\,\mathscr D_c\mathcal M^K{}_L\,\mathscr D^c\mathcal M^L{}_J\nonumber\\
&+\frac{1}{192\phi_+^2}F^{ab-I}F^{-J}_{ab}\,(\eta_{IJ}-\mathcal M_{IJ})\,\mathscr D_c\mathcal M^K{}_L\,\mathscr D^c\mathcal M^L{}_K\Big]\nonumber\\
+\mathcal D^2\mathcal H\,&\Big[\frac{1}{32\phi_+^4}F^{ab-I}F^{-J}_{ab}F^{cd-K}F^{-L}_{cd}\,(\eta_{IK}-\mathcal M_{IK})(\eta_{JL}-\mathcal M_{JL})\nonumber\\
&-\frac{1}{64\phi_+^4}F^{ab-I}F^{-J}_{ab}F^{cd-K}F^{-L}_{cd}\,(\eta_{IJ}-\mathcal M_{IJ})(\eta_{KL}-\mathcal M_{KL})\Big]+\text{h.c.}\,,\label{N4mattcoupHD}
\end{align}
up to fermionic terms. The latter depend on the $\varphi^{I(0)}_{ij}$ themselves rather than only on $\mathcal M^{IJ}$, and writing them explicitly requires a choice of $\mathrm{SU}(4)$ gauge (see for instance \cite{deRoo:1984zyh} for $n_V=1$). We have used the notation $\mathcal M^I{}_J:=\mathcal M^{IK}\eta_{KJ}$. It is straightforward to check that for $n_V=0$, \eqref{N4mattcoupHD} reduces to \eqref{eq:purePHD}.

We emphasize here that the four-derivative invariants obtained in this section are those induced by the conformal supergravity action \eqref{eq:BosLag} and are thus parametrized by a holomorphic function of the coset scalars $\phi_\alpha$. At this order in derivatives, there also exist $F^4$ invariants which are instead parametrized by functions of the scalars of the coset \eqref{eq:coset}, and which are not captured by this construction. We refer to \cite{Bossard:2013rza} for a detailed discussion.

As an example, let us finally consider the heterotic string compactified on $T^6$, whose massless sector generically contains $n_V=22$ vector multiplets. At tree level and at first order in $\alpha'$, its four-derivative couplings should be captured by \eqref{N4mattcoupHD} for a specific function $\mathcal H_{\text{Het.}}$, since the additional $F^4$ invariants mentioned above only arise at one loop. The function $\mathcal H_{\text{Het.}}$ can be read off from the Weyl-squared term alone, whose coefficient is not affected by field redefinitions. In our conventions, the ten-dimensional heterotic Lagrangian \cite{Bergshoeff:1989de} contains, in the Einstein frame, the terms
\begin{equation}
e^{-1}\mathcal L^{(10)}_{\text{Het.}}=\frac{1}{2\kappa_{10}^2}\Big(-R+\frac{\alpha'}{8}\,e^{-\sigma/2}\,R^{MNPQ}R_{MNPQ}+\dots\Big)\,,
\end{equation}
where $\sigma$ is the ten-dimensional dilaton. For a suitable normalization of the vector fields, the reduction on $T^6$ then gives, in the four-dimensional Einstein frame (see \textit{e.g.}~\cite{Sen:1994fa}),
\begin{equation}
e^{-1}\mathcal L^{(4)}=-\frac{1}{2\kappa^2}\,R-\frac{1}{4\kappa^2}\,e^{-2\sigma_4}\,\mathcal M_{IJ}\,F^I_{ab}F^{ab\,J}+\frac{\alpha'}{16\kappa^2}\,e^{-2\sigma_4}\,C^{abcd}C_{abcd}+\dots\,,
\end{equation}
where we only display the terms that are needed below. The four-dimensional dilaton $\sigma_4$ is defined by $e^{-2\sigma_4}=e^{-\sigma/2}\sqrt{\det G}$, with $G$ the internal part of the ten-dimensional Einstein frame metric. Comparing the vector kinetic terms with \eqref{eq:L2dmatter} gives $e^{-2\sigma_4}=1/|\phi_+|^2=\mathrm{Im}\,\tau$, where $\tau$ is the four-dimensional axion-dilaton defined in Appendix~\ref{sec:coset}. In \eqref{N4mattcoupHD}, the Weyl squared term has coefficient $\frac12\,\mathrm{Re}\,\mathcal H$, so that $\mathrm{Re}\,\mathcal H=\frac{\alpha'}{8\kappa^2}\,\mathrm{Im}\,\tau$. Since $\mathcal H$ is holomorphic, this implies
\begin{equation}
\mathcal H_{\text{Het.}}(\tau)=-\frac{i\,\alpha'}{8\kappa^2}\,\tau\,,\label{eq:Hhet}
\end{equation}
up to an imaginary constant.

\section{Higher-derivative corrections on two-derivative solutions}\label{cons_trunc}

The Poincar\'e Lagrangian \eqref{eq:PHDdef} contains an infinite series of higher-derivative terms. Beyond four derivatives, these are generated by the corrections $\Phi^{(n)}$ with $n\geq1$ to the auxiliary fields, see \eqref{eq:4derdef}. In this section, we show that for pure supergravity ($n_V=0$) with a constant function $\mathcal H$, these corrections vanish whenever the Poincar\'e fields satisfy their two-derivative field equations. To this end, we show that $\Phi^{(0)}$ still solves the full field equations \eqref{eq:intc1}--\eqref{Ddef} of the auxiliary fields on such configurations. The auxiliary fields are then given exactly by their leading-order solutions $\Phi^{(0)}$, and the higher-derivative Lagrangian reduces to $\mathcal L_{2\partial}+\mathcal L_{4\partial}$. We then show that the four-derivative corrections to the field equations of the Poincar\'e fields vanish as well on such configurations. As a result, any solution of the two-derivative theory also solves the field equations of the full higher-derivative theory. As in the previous sections, we restrict ourselves to the bosonic sector.

We start by collecting the two-derivative field equations of the Poincar\'e fields, written in terms of the rescaled fields \eqref{eq:rescaling}. For the coset scalars, they read
\begin{equation}\label{Peoml}
\mathscr D^a\bar P_a=\frac{1}{2\phi_+^2}\,F^{ab-I}F^{-J}_{ab}\,\eta_{IJ}\,.
\end{equation}
In deriving this equation from the Lagrangian \eqref{eq:Lvm2g}, one must take into account the constraint \eqref{SU11constraint}.\footnote{This can be done by considering the variations $\delta\phi_\alpha=\Sigma\,\varepsilon_{\alpha\beta}\phi^\beta$, with $\Sigma$ an arbitrary complex function, which preserve \eqref{SU11constraint}. Under these variations, one finds $\delta\phi_\pm=\pm\Sigma^*\phi_\pm^*$, $\delta P_\mu=\mathscr D_\mu\Sigma^*$ and $\delta a_\mu=\mathrm i\,(\Sigma P_\mu-\Sigma^*\bar P_\mu)$, and \eqref{Peoml} follows from gathering terms proportional to $\Sigma^*$.}
In terms of the leading-order solution $T^{(0)}_{ab}{}^{ij}$, given by \eqref{eq:Teom1} at $\lambda=0$, the above coset scalar equation can also be written as
\begin{equation}\label{Peom_leading}
\mathscr D^a\bar P_a=\frac14\,T^{(0)}_{ab}{}^{ij}\,T^{(0)ab\,kl}\,\varepsilon_{ijkl}\,.
\end{equation}
Since the vector fields do not appear in $\mathcal L_{\text{CSG}}$, their field equations follow from the superconformal Lagrangian \eqref{eq:Lvm} alone. Before substituting the solutions for the auxiliary fields, they read
\begin{equation}\label{Maxwelleom}
\mathscr D^a\big(G_{ab}^{I\,+}+G_{ab}^{I\,-}\big)=0\,,
\end{equation}
with
\begin{equation}\label{Gdef}
G_{ab}^{I\,+}=\frac{\phi_-}{\phi_+}\,F_{ab}^{I\,+}+\frac{2}{\phi_+}\,T_{ab\,ij}\,\varphi^{ijI}\,,
\end{equation}
and $G_{ab}^{I\,-}:=(G_{ab}^{I\,+})^*$. These equations hold to all orders in $\lambda$, so that the Maxwell equations can only receive higher-derivative corrections through the fields $T_{ab\,ij}$ and $\varphi^{ijI}$ appearing in \eqref{Gdef}. At leading order, using the Bianchi identity
\begin{equation}\label{Bianchi}
\mathscr D^a\big(F_{ab}^{I\,+}-F_{ab}^{I\,-}\big)=0
\end{equation}
they can be recast as
\begin{equation}\label{Maxwell_leading}
\mathscr D^aT^{(0)}_{ab\,ij}=-\frac12\,P^a\,T^{(0)}_{ab}{}^{kl}\,\varepsilon_{ijkl}\,.
\end{equation}
Finally, the two-derivative Einstein equations read
\begin{align}\label{Einstein_leading}
R_{\mu\nu}-\frac12R\,g_{\mu\nu}=&\,\frac{1}{|\phi_+|^2}F^I_{\mu\rho}F_\nu{}^{\rho J}\eta_{IJ}-\frac{1}{4|\phi_+|^2}g_{\mu\nu}F^I_{\rho\sigma}F^{\rho\sigma J}\eta_{IJ}\nonumber\\
&-P_\mu\bar P_\nu-\bar P_\mu P_\nu+P_\rho\bar P^\rho g_{\mu\nu}\,,
\end{align}
or, in terms of $T^{(0)}_{ab\,ij}$,
\begin{equation}\label{Einstein_leading_1}
R_{\mu\nu}=-2\,T^{(0)}_{\mu\rho\,ij}\,T^{(0)}_\nu{}^{\rho\,ij}-P_\mu\bar P_\nu-\bar P_\mu P_\nu\,.
\end{equation}
These forms of the two-derivative field equations will be convenient below.

We now turn to the auxiliary fields. Compared to their leading-order form, the field equations \eqref{eq:intc1}--\eqref{Ddef} contain additional terms involving $\mathbb D^{ij}{}_{kl}$, $\mathbb E^{ij}$, $\mathbb T_{ab}^{ij}$ and $\mathbb V_a{}^i{}_j$, defined in \eqref{Xdef}, \eqref{eq:Eeom1}, \eqref{mathcal_M_def} and \eqref{mathbbVdef}. The leading-order solutions therefore remain exact solutions, provided these quantities vanish when evaluated on $\Phi^{(0)}$. For constant $\mathcal H$, this is immediate for $\mathbb D^{ij}{}_{kl}$ and $\mathbb E^{ij}$, since all their terms involve $D^{ij}{}_{kl}$, $E_{ij}$ or $R(V)_{ab}{}^i{}_j$, which vanish at leading order. Showing that $\mathbb T_{ab}^{ij}$ and $\mathbb V_a{}^i{}_j$ also vanish requires more effort, and makes use of the two-derivative field equations \eqref{Peom_leading}, \eqref{Maxwell_leading} and \eqref{Einstein_leading_1}. The remaining corrections in \eqref{Ddef} then vanish as well, so that all the auxiliary fields are given exactly by their leading-order solutions.

We finally turn to the four-derivative corrections to the field equations of the Poincar\'e fields. Since neither $T_{ab\,ij}$ nor $\varphi^{ijI}$ is corrected, the Maxwell equations \eqref{Maxwelleom} keep their two-derivative form. The coset scalars, on the other hand, appear explicitly in the conformal supergravity Lagrangian \eqref{eq:BosLag}. For constant $\mathcal H$, they enter through $P_a$ and its conjugate, but also through the composite $\mathrm{U}(1)$ connection $a_\mu$ contained in the covariant derivatives of $T_{ab}{}^{ij}$ and $P_a$. The variation of $\mathcal L_{\text{CSG}}$ with respect to the coset scalars therefore takes the form
\begin{equation}\label{eq:dLCSG}
\delta\mathcal L_{\text{CSG}}=\big(C^a\,\delta P_a+\text{h.c.}\big)+J^\mu\,\delta a_\mu\,,
\end{equation}
where $J^\mu$ is the $\mathrm{U}(1)$ current of $\mathcal L_{\text{CSG}}$. Note that the auxiliary fields can be kept fixed in this variation, since they satisfy their own field equations. We give the explicit expressions of $C_a$ and $J^a$ in Appendix~\ref{cos_ein_corr}, and one can check that both vanish upon using the two-derivative field equations, so that \eqref{Peoml} is not corrected. Similarly, the corrections $\mathcal K_{\mu\nu}$ to the Einstein equations induced by $\mathcal L_{\text{CSG}}$ are given in Appendix~\ref{cos_ein_corr}. Although this requires more effort, we have checked that they also vanish upon using the two-derivative field equations.

We conclude that, for pure $N=4$ supergravity with a constant holomorphic function $\mathcal H$, every solution of the two-derivative theory, together with the leading-order solutions for the auxiliary fields, also solves the full higher-derivative theory. On these solutions, the Lagrangian moreover truncates to four derivatives. Analogous results were obtained for pure ungauged $N=3$ supergravity~\cite{Hegde:2022wnb}, as well as for minimal $N=2$ supergravity, both ungauged~\cite{Charles:2016wjs,Charles:2017dbr} and gauged~\cite{Bobev:2021oku}. Note finally that the above conclusions no longer hold for a non-constant holomorphic function $\mathcal H$, or in the presence of additional vector multiplets.

Let us finally observe that, for constant $\mathcal H$, the above results are reflected in the structure of the four-derivative Lagrangian \eqref{eq:purePHD}. We first note that the Weyl squared terms combine into 
\begin{equation}
\tfrac12\,\mathrm{Re}\,\mathcal H\,C^{abcd}C_{abcd}-\mathrm{Im}\,\mathcal H\,\mathrm{Im}\big(C^{abcd}C^-_{abcd}\big)\,,
\end{equation}
where the second term is proportional to the Pontryagin density. Using $C^{abcd}C_{abcd}=E_{\text{GB}}+2R^{ab}R_{ab}-\tfrac23R^2$, where $E_{\text{GB}}$ is the Gauss--Bonnet term, together with the two-derivative field equations \eqref{Peoml}, \eqref{Maxwell_leading} and \eqref{Einstein_leading_1}, one finds after some algebra that, on any solution of the two-derivative theory and up to total derivatives,
\begin{equation}
e^{-1}\mathcal L_{4\partial}=\frac12\,\mathrm{Re}\,\mathcal H\,E_{\text{GB}}-\mathrm{Im}\,\mathcal H\,\mathrm{Im}\big(C^{abcd}C^-_{abcd}\big)\,.\label{eq:L4onshell}
\end{equation}
For constant $\mathcal H$, the four-derivative Lagrangian thus reduces to topological terms on such configurations. This also provides a non-trivial check of the relative coefficients in \eqref{eq:purePHD}.

\section{Conclusions}
\label{conclusion}

In this paper, we derived the higher-derivative deformations of $N=4$ Poincar\'e supergravity that descend from the general $N=4$ conformal supergravity action of \cite{Butter:2016mtk,Butter:2019edc}. They are parametrized by an arbitrary holomorphic function of the $\mathrm{SU}(1,1)/\mathrm{U}(1)$ scalars. Starting from the superconformal theory with $6+n_V$ vector multiplets \cite{deRoo:1984zyh}, we fixed the extra superconformal symmetries and eliminated the auxiliary fields iteratively, order by order in derivatives. Since the deformation only involves the off-shell Weyl multiplet, the resulting Poincar\'e theory is supersymmetric at each order of the iteration. We gave all bosonic terms explicitly up to four derivatives, for both the pure and the matter-coupled theories. We also identified the function that corresponds to the tree-level four-derivative couplings of the heterotic string on $T^6$. Finally, for pure supergravity with a constant function, we showed that every bosonic solution of the two-derivative theory also solves the full higher-derivative theory. We conclude by outlining some directions for future work.

A first extension concerns gauged supergravity. Matter-coupled $N=4$ gaugings were constructed at the two-derivative level in \cite{deRoo:1985jh}. It would be natural to consider these gaugings already in the superconformal setup with the higher-derivative deformation, and to carry the same iterative elimination of auxiliary fields through to the Poincar\'e frame. The embedding-tensor formalism for $N=4$ supergravity \cite{Schon:2006kz} provides a duality-covariant description in which the various gaugings are treated uniformally. It would then be interesting to implement this formalism directly in the superconformal frame, as this could allow a general description of higher-derivative deformations of gauged $N=4$ supergravities.

Our construction is also closely related to recent work on $N=2$ higher-derivative supergravity. The same strategy of eliminating the auxiliary fields of conformal supergravity to obtain a higher-derivative Poincar\'e theory was employed in the $N=2$ gauged case in \cite{Bobev:2020egg,Bobev:2021oku}, where the four-derivative action is governed by two constants and leads to subleading corrections, in the large $N$ expansion, to supersymmetric partition functions and black hole thermodynamics. Analogous analyses were carried out in five dimensions in \cite{Bobev:2021qxx}. It would be interesting to understand how our class of $N=4$ invariants reduces to the $N=2$ ones under a suitable truncation, and, once gaugings are incorporated as described above, to pursue similar holographic applications in the $N=4$ setting.

Our results also open the way to studying supersymmetric solutions and black hole entropy directly in higher-derivative $N=4$ supergravity. As mentioned in the introduction, most macroscopic computations of subleading corrections to the entropy of $N=4$ black holes rely on a truncation to $N=2$ supergravity. In this context, two difficulties were pointed out in \cite{LopesCardoso:2006ugz,deWit:2007maa}. First, the truncation discards two gravitino multiplets, which contain four of the six graviphotons, and the subleading corrections depend on how these fields are accounted for. Second, for small black holes, whose horizon area vanishes in the two-derivative theory, the subleading corrections were found to disagree with the microscopic results. The invariants derived here make it possible to revisit these questions in a fully $N=4$ setting. Since in the superconformal frame the supersymmetry transformation rules are unaffected by the deformation, the off-shell Killing spinor analysis is particularly tractable. It has already been used to show that flat spacetime is the only fully supersymmetric background of the theories considered here \cite{Bhattacharjee:2025qro}, and that the constant-moduli extremal attractor solutions of the pure two-derivative theory are $\tfrac14$-BPS \cite{Bhattacharjee:2026lzl}. With the explicit higher-derivative Lagrangian at hand, a classification of the $\tfrac12$-BPS configurations, such as $AdS_2\times S^2$, should lead to an entropy formula expressed in terms of the holomorphic function. This formula could then be compared with the microscopic results, in particular for small black holes. Similarly, the $\tfrac14$-BPS solutions can be used to construct complex rotating saddles that contribute to the supersymmetric index \cite{Iliesiu:2021are}, as recently studied in the $N=2$ setting \cite{Hegde:2024hsv}, and to compare the result with the entropy formula.

Finally, our results bear on the potential $\mathrm{U}(1)$ anomaly of $N=4$ supergravity discussed in the introduction. This anomaly manifests itself in one-loop amplitudes that do not conserve the $\mathrm{U}(1)$ charge \cite{Carrasco:2013ypa}. Evidence was given in \cite{Bern:2017rjw} that these amplitudes can be cancelled by a finite local counterterm, in which curvature-squared terms are multiplied by a logarithmic function of the scalars. Its supersymmetric completion should therefore be one of the invariants derived here, for a non-constant holomorphic function. It would be interesting to identify this function and to compare the tree-level amplitudes generated by the corresponding invariant with the anomalous one-loop amplitudes, as proposed in \cite{Bern:2017rjw}. We hope to return to these questions in the near future.

\section*{Acknowledgements}
We thank Bernard de Wit, Daniel Butter and Guillaume Bossard for useful discussions. FC is grateful to IISER Trivandrum and ICTS Bangalore for their hospitality during the completion of this work. FC was funded by a Deutsche Forschungsgemeinschaft (DFG, German Research Foundation) – Project No. 521509185 and also acknowledges the support of The International Network on Quantum Fields and Strings. BS is grateful to AEI Potsdam and ICTS Bangalore for hospitality during the completion of this work. BS research is partially supported by the ANRF MATRICS Advanced Research Grant ANRF/ARGM/2025/000640/TS, Government of India. We used AI (Claude Anthropic) to copy-edit parts of the manuscript and to check some of the calculations in Section 4. The authors
take full responsibility for all results and conclusions.  

\begin{appendix}
\section{Notations and conventions}\label{not_conv}

We use the mostly-plus signature for the metric. The $\mathrm{SO}(1,3)$ Levi-Civita tensor $\varepsilon_{abcd}$ is totally antisymmetric with $\varepsilon_{0123}=1$. The dual of an antisymmetric rank-two tensor is defined as
\begin{equation}
\tilde{F}_{ab} := \tfrac{\mathrm{i}}{2}\,\varepsilon_{abcd}\,F^{cd}\,,
\end{equation}
and the self-dual and anti-self-dual parts are given by the projections
\begin{equation}
\label{asddef}
F^{\pm}_{ab} := \tfrac12\big(F_{ab}\pm\tilde{F}_{ab}\big)\,.
\end{equation}
For a real tensor $F_{ab}$, this implies $\big(F^{\pm}_{ab}\big)^{*} = F^{\mp}_{ab}$.
Round and square brackets denote symmetrization and antisymmetrization of indices, respectively, both with unit weight. For instance,
\begin{align}
A_{[i}B_{j]} &= \tfrac12\big(A_iB_j-A_jB_i\big)\,.
\end{align}

A bar on a fermion denotes the Majorana conjugate,
\begin{equation}
\label{eq:Majorana}
\bar{\Lambda}_i = \Lambda_i^{\,T}\,C\,,
\end{equation}
where $C$ is the charge conjugation matrix. We use a chiral notation in which the SU(4) R-symmetry indices are raised and lowered by complex conjugation. For instance,
\begin{align}
E^{ij} &= (E_{ij})^{*}\,,\qquad T_{ab}{}^{ij} = (T_{abij})^{*}\,, &&\text{for bosons}\,,\label{chiral_bos}\\
\Lambda_i &= i\gamma^0 C^{-1}\big(\Lambda^i\big)^{*}\,, &&\text{for fermions}\,.\label{chiral_ferm}
\end{align}
For fermions, the index position indicates chirality: $\Lambda_i$ and $\Lambda^i$ denote the left- and right-handed components of a Majorana spinor, and \eqref{chiral_ferm} is the corresponding Majorana condition. It implies that the Majorana conjugate of the left-handed component coincides with the Dirac conjugate of the right-handed one, and vice versa. Note that for the antisymmetric Lorentz tensor $T_{ab}{}^{ij}$, the SU(4) index position instead indicates duality: $T_{ab}{}^{ij}$ is anti-self-dual while its complex conjugate $T_{abij}$ is self-dual.

\section{Results in the U(1) triangular gauge}\label{sec:coset}
As discussed in Section~\ref{N4Weylmultiplet}, the coset scalars $\phi_\alpha$ of the $N=4$ Weyl multiplet parametrize $\mathrm{SU}(1,1)/\mathrm{U}(1)$. In the literature, this scalar sector is often described in the so-called triangular gauge, in terms of a complex axion-dilaton field $\tau$. For convenience, we present the results of Section~\ref{sec:add_vec} in this gauge.

\subsection*{Fixing the gauge}
We first map the coset representative $U\in\mathrm{SU}(1,1)$ defined in \eqref{phitransf} to an $\mathrm{SL}(2,\mathbb{R})$ matrix by means of the Cayley transformation
\begin{equation}
V:=\mathcal{C}\,U\,\mathcal{C}^{-1}=\begin{pmatrix}
\mathrm{Re}(\phi_1+\phi_2)&-\mathrm{Im}(\phi_1+\phi_2)\\[1mm]
\mathrm{Im}(\phi_1-\phi_2)&\mathrm{Re}(\phi_1-\phi_2)
\end{pmatrix}\,,\qquad
\mathcal{C}=\frac{1}{\sqrt{2}}\begin{pmatrix}
1&1\\[1mm]
-i&i
\end{pmatrix}\,.
\end{equation}
Under the rigid $\mathrm{SU}(1,1)$ and local $\mathrm{U}(1)$ transformations \eqref{phitransf}, $V$ transforms as
\begin{equation}\label{Vtransf}
V\longrightarrow\mathcal{S}\,V\begin{pmatrix}\cos\theta(x)&\sin\theta(x)\\-\sin\theta(x)&\cos\theta(x)\end{pmatrix}\,,\qquad\mathcal{S}=\mathcal{C}\,\mathcal{R}\,\mathcal{C}^{-1}\in\mathrm{SL}(2,\mathbb{R})\,.
\end{equation}
We use the local $\mathrm{U}(1)\cong\mathrm{SO}(2)$ to impose the triangular gauge
\begin{equation}\label{eq:gauge}
\mathrm{Im}(\phi_1-\phi_2)=0\,,
\end{equation}
and parametrize the two remaining real scalars by the axion-dilaton
\begin{equation}\label{eq:tau}
\tau:=i\,\frac{\phi_1+\phi_2}{\phi_1-\phi_2}\,,\qquad\text{such that}\qquad
\phi_1=\frac{1-i\tau}{2\sqrt{\mathrm{Im}\,\tau}}\,,\quad\phi_2=-\frac{1+i\tau}{2\sqrt{\mathrm{Im}\,\tau}}\,.
\end{equation}
The coset representative then takes the upper-triangular form
\begin{equation}\label{eq:cosrep}
V=\begin{pmatrix}
(\mathrm{Im}\,\tau)^{1/2}&\mathrm{Re}\,\tau\,(\mathrm{Im}\,\tau)^{-1/2}\\[1mm]
0&(\mathrm{Im}\,\tau)^{-1/2}
\end{pmatrix}=e^{\mathrm{Re}\,\tau\,\mathbf{e}}\,e^{\frac12\ln(\mathrm{Im}\,\tau)\,\mathbf{h}}\,,
\end{equation}
where $\mathbf{h}$, $\mathbf{e}$ and $\mathbf{f}$ denote the generators of $\mathfrak{sl}(2,\mathbb{R})$,
\begin{equation}\label{eq:gen}
\mathbf{h}=\begin{pmatrix}1&0\\0&-1\end{pmatrix}\,,\qquad
\mathbf{e}=\begin{pmatrix}0&1\\0&0\end{pmatrix}\,,\qquad
\mathbf{f}=\begin{pmatrix}0&0\\1&0\end{pmatrix}\,.
\end{equation}
The rigid $\mathrm{SL}(2,\mathbb{R})$ acts on $\tau$ by fractional linear transformations,
\begin{equation}\label{eq:SL2t}
\tau\longrightarrow\frac{a\tau+b}{c\tau+d}\,,\qquad\mathcal{S}=\begin{pmatrix}a&b\\c&d\end{pmatrix}\,,
\end{equation}
so that the generators \eqref{eq:gen} act infinitesimally as $\delta_{\mathbf{h}}\tau=2\tau$, $\delta_{\mathbf{e}}\tau=1$ and $\delta_{\mathbf{f}}\tau=-\tau^2$. The transformations generated by $\mathbf{h}$ and $\mathbf{e}$ preserve the triangular form \eqref{eq:cosrep}, whereas those generated by $\mathbf{f}$ must be supplemented by a compensating rotation \eqref{Vtransf}. For an infinitesimal transformation $\Lambda=\epsilon_{\mathbf{h}}\mathbf{h}+\epsilon_{\mathbf{e}}\mathbf{e}+\epsilon_{\mathbf{f}}\mathbf{f}$, one finds
\begin{equation}\label{eq:comp}
\delta_\Lambda V=\Lambda\,V+\theta_\Lambda\,V\,(\mathbf{e}-\mathbf{f})\,,\qquad\theta_\Lambda=\epsilon_{\mathbf{f}}\,\mathrm{Im}\,\tau\,,
\end{equation}
where $\theta_\Lambda$ is the field-dependent angle of the compensating rotation.

In the triangular gauge, the combinations \eqref{PHIdef} of the coset scalars become
\begin{equation}\label{eq:phipmtri}
\phi_+=\phi_+^*=(\mathrm{Im}\,\tau)^{-1/2}\,,\qquad\phi_-=i\,\bar\tau\,(\mathrm{Im}\,\tau)^{-1/2}\,.
\end{equation}
The Maurer--Cartan form and the composite $\mathrm{U}(1)$ connection \eqref{PPA} read
\begin{equation}\label{eq:Patri}
P_\mu=\frac{\partial_\mu\bar\tau}{2i\,\mathrm{Im}\,\tau}\,,\qquad\bar P_\mu=-\frac{\partial_\mu\tau}{2i\,\mathrm{Im}\,\tau}\,,\qquad a_\mu=\frac{\partial_\mu\mathrm{Re}\,\tau}{2\,\mathrm{Im}\,\tau}\,,
\end{equation}
and the holomorphic function $\mathcal{H}$ becomes a holomorphic function of $\tau$, with coset derivatives \eqref{eq:cosetder}
\begin{equation}\label{eq:amu}
\mathcal{D}\mathcal{H}=-2i\,\mathrm{Im}\,\tau\,\partial_\tau\mathcal{H}\,,\qquad
\mathcal{D}^2\mathcal{H}=4i\,\mathrm{Im}\,\tau\,\partial_\tau\mathcal{H}-4\,(\mathrm{Im}\,\tau)^2\,\partial_\tau^2\mathcal{H}\,.
\end{equation}
The first relation follows from $\mathscr{D}_\mu\mathcal{H}=\bar P_\mu\,\mathcal{D}\mathcal{H}$, and the second from $\mathscr{D}_\mu(\mathcal{D}\mathcal{H})=\bar P_\mu\,\mathcal{D}^2\mathcal{H}$, where $\mathscr{D}_\mu$ includes the composite connection $a_\mu$. Note that $\mathcal{D}^2\mathcal{H}$ differs from $(-2i\,\mathrm{Im}\,\tau\,\partial_\tau)^2\mathcal{H}$, since $\mathcal{D}$ does not preserve the gauge condition \eqref{eq:gauge}.

\subsection*{Higher-derivative Lagrangian in the triangular gauge}
Substituting \eqref{eq:phipmtri}--\eqref{eq:amu} into \eqref{eq:L2dmatter} and \eqref{N4mattcoupHD} gives the higher-derivative Poincar\'e Lagrangian coupled to $n_V$ vector multiplets in terms of $\tau$. Note that $\tau$, $F^I_{ab}$ and $\mathcal M^{IJ}$ are neutral under the local $\mathrm{U}(1)$, so that the composite connection $a_\mu$ does not appear in their covariant derivatives $\mathscr{D}_a$. It only enters through the derivatives of charged quantities, for which \eqref{eq:Patri} gives
\begin{align}
\phi_+\,\mathscr{D}_a\Big(\frac{1}{\phi_+}F^{-I\,ab}\Big)&=\mathscr D_aF^{-I\,ab}+\frac{i}{2\,\mathrm{Im}\,\tau}\,\mathscr D_a\bar\tau\,F^{-I\,ab}\,,\nonumber\\
\mathscr{D}_aP^a&=\frac{1}{2i\,\mathrm{Im}\,\tau}\Big(\mathscr D^a\mathscr D_a\bar\tau-\frac{i}{\mathrm{Im}\,\tau}\,\mathscr D_a\bar\tau\,\mathscr D^a\bar\tau\Big)\,.
\end{align}
Using the rescaled fields \eqref{eq:rescaling}, the two-derivative part of the Lagrangian reads
\begin{align}
\kappa^2e^{-1}\mathcal{L}_{2\partial}=&-\frac{1}{4}R-\frac{\mathrm{Im}\,\tau}{4}F^{+I}_{ab}F^{J\,ab}\mathcal M_{IJ}-\frac{i\,\mathrm{Re}\,\tau}{4}F^{+I}_{ab}F^{J\,ab}\eta_{IJ}\nonumber\\
&-\frac{1}{8\,(\mathrm{Im}\,\tau)^{2}}\mathscr D_a\tau\,\mathscr D^a\bar\tau+\frac{1}{32}\mathscr D_a\mathcal M^I{}_J\,\mathscr D^a\mathcal M^J{}_I+\text{h.c.}\,,\label{eq:L2dtri}
\end{align}
so that $\mathrm{Im}\,\tau\,\mathcal{M}_{IJ}$ is the gauge kinetic matrix, while the axion $\mathrm{Re}\,\tau$ couples to the vectors only through the $\theta$-like term. The four-derivative part takes the form
\begin{equation}
e^{-1}\mathcal{L}_{4\partial}=\mathcal{H}\,X_0+\partial_\tau\mathcal{H}\,X_1+\partial_\tau^2\mathcal{H}\,X_2+\text{h.c.}\,,\label{eq:L4dtri}
\end{equation}
up to fermionic terms, with
\begin{align}
X_0=&\frac{1}{2}C^{abcd}C^{-}_{abcd}-\mathrm{Im}\,\tau\,R^{ab}F^{-I\,c}{}_aF^{+J}_{cb}\,(\eta_{IJ}-\mathcal M_{IJ})\nonumber\\
&-2\,\mathrm{Im}\,\tau\,\Big(\mathscr D_aF^{-I\,ab}+\frac{i}{2\,\mathrm{Im}\,\tau}\mathscr D_a\bar\tau\,F^{-I\,ab}\Big)\,\Big(\mathscr D_cF^{+J\,c}{}_b-\frac{i}{2\,\mathrm{Im}\,\tau}\mathscr D_c\tau\,F^{+J\,c}{}_b\Big)\,(\eta_{IJ}-\mathcal M_{IJ})\nonumber\\
&+\frac{1}{4\,(\mathrm{Im}\,\tau)^{2}}\,\Big(\mathscr D^a\mathscr D_a\tau+\frac{i}{\mathrm{Im}\,\tau}\mathscr D_a\tau\,\mathscr D^a\tau\Big)\,\Big(\mathscr D^b\mathscr D_b\bar\tau-\frac{i}{\mathrm{Im}\,\tau}\mathscr D_b\bar\tau\,\mathscr D^b\bar\tau\Big)\nonumber\\
&+\frac{1}{2\,(\mathrm{Im}\,\tau)^{2}}R_{ab}\,\mathscr D^a\tau\,\mathscr D^b\bar\tau-\frac{1}{6\,(\mathrm{Im}\,\tau)^{2}}R\,\mathscr D_a\tau\,\mathscr D^a\bar\tau\nonumber\\
&+\frac{1}{16\,(\mathrm{Im}\,\tau)^{4}}\mathscr D_a\tau\,\mathscr D^a\tau\,\mathscr D_b\bar\tau\,\mathscr D^b\bar\tau+\frac{1}{48\,(\mathrm{Im}\,\tau)^{4}}\,\big(\mathscr D_a\tau\,\mathscr D^a\bar\tau\big)^2\nonumber\\
&-\frac{1}{\mathrm{Im}\,\tau}\mathscr D^a\bar\tau\,\mathscr D^b\tau\,F^{+I}_{ac}F^{-J}{}_b{}^c\,(\eta_{IJ}-\mathcal M_{IJ})\nonumber\\
&+\frac{(\mathrm{Im}\,\tau)^{2}}{8}F^{+I\,ab}F^{+J}_{ab}F^{-K\,cd}F^{-L}_{cd}\,(\eta_{IK}-\mathcal M_{IK})\,(\eta_{JL}-\mathcal M_{JL})\nonumber\\
&+\frac{(\mathrm{Im}\,\tau)^{2}}{16}F^{+I\,ab}F^{+J}_{ab}F^{-K\,cd}F^{-L}_{cd}\,(\eta_{IJ}-\mathcal M_{IJ})\,(\eta_{KL}-\mathcal M_{KL})\nonumber\\
&-i\,F^{-I\,ab}\,\mathscr D_{[a}\bar\tau\,\mathscr D_{c]}F^{-J\,c}{}_b\,(\eta_{IJ}-\mathcal M_{IJ})+i\,F^{+I\,ab}\,\mathscr D_{[a}\tau\,\mathscr D_{c]}F^{+J\,c}{}_b\,(\eta_{IJ}-\mathcal M_{IJ})\nonumber\\
&
+\frac{i}{4}F^{-I\,ab}F^{-J}_{ab}\,\Big(\mathscr D^c\mathscr D_c\bar\tau-\frac{i}{\mathrm{Im}\,\tau}\mathscr D_c\bar\tau\,\mathscr D^c\bar\tau\Big)\,(\eta_{IJ}-\mathcal M_{IJ})\nonumber\\
&-\frac{i}{4}F^{+I\,ab}F^{+J}_{ab}\,\Big(\mathscr D^c\mathscr D_c\tau+\frac{i}{\mathrm{Im}\,\tau}\mathscr D_c\tau\,\mathscr D^c\tau\Big)\,(\eta_{IJ}-\mathcal M_{IJ})\nonumber\\
&+2\,\mathrm{Im}\,\tau\,F^{-I\,ab}\,\Big(\mathscr D_cF^{+J\,c}{}_b-\frac{i}{2\,\mathrm{Im}\,\tau}\mathscr D_c\tau\,F^{+J\,c}{}_b\Big)\,\mathcal M_{IK}\,\mathscr D_a\mathcal M^K{}_J\nonumber\\
&-\mathrm{Im}\,\tau\,F^{-I\,ab}F^{+J\,c}{}_b\,(\eta_{IK}-\mathcal M_{IK})\,\Big(\mathscr D_a\mathscr D_c\mathcal M^K{}_J-\frac{1}{2}\mathscr D_a\mathcal M^K{}_L\,\mathscr D_c\mathcal M^L{}_J\Big)\nonumber\\
&+\frac{i}{2}F^{-I\,ab}F^{-J\,c}{}_b\,(\eta_{IK}-\mathcal M_{IK})\,\mathscr D_{[a}\bar\tau\,\mathscr D_{c]}\mathcal M^K{}_J\nonumber\\
&-\frac{i}{2}F^{+I\,ab}F^{+J\,c}{}_b\,(\eta_{IK}-\mathcal M_{IK})\,\mathscr D_{[a}\tau\,\mathscr D_{c]}\mathcal M^K{}_J\nonumber\\
&-\frac{1}{32}\,\mathcal M^I{}_J\,\mathscr D_a\mathcal M^J{}_K\,\mathscr D^a\mathcal M^K{}_L\,\mathscr D_b\mathcal M^L{}_M\,\mathscr D^b\mathcal M^M{}_I\nonumber\\
&+\frac{1}{64}\mathscr D_a\mathcal M^I{}_J\,\mathscr D_b\mathcal M^J{}_K\,\mathscr D^a\mathcal M^K{}_L\,\mathscr D^b\mathcal M^L{}_I-\frac{1}{768}\,\big(\mathscr D_a\mathcal M^I{}_J\,\mathscr D^a\mathcal M^J{}_I\big)^2\nonumber\\
&+\frac{i}{64}\varepsilon^{abcd}\mathcal M^I{}_J\,\mathscr D_a\mathcal M^J{}_K\,\mathscr D_b\mathcal M^K{}_L\,\mathscr D_c\mathcal M^L{}_M\,\mathscr D_d\mathcal M^M{}_I\,,\label{eq:X0}
\end{align}
\begin{align}
X_1=&-\frac{i\,(\mathrm{Im}\,\tau)^{2}}{2}F^{-I}_{ab}F^{-J}_{cd}C^{abcd}\,(\eta_{IJ}-\mathcal M_{IJ})\nonumber\\
&-2\,\mathrm{Im}\,\tau\,\mathscr D_a\tau\,F^{-I\,ab}\,\Big(\mathscr D_cF^{+J\,c}{}_b-\frac{i}{2\,\mathrm{Im}\,\tau}\mathscr D_c\tau\,F^{+J\,c}{}_b\Big)\,(\eta_{IJ}-\mathcal M_{IJ})\nonumber\\
&+\frac{1}{4\,(\mathrm{Im}\,\tau)^{2}}\mathscr D_a\tau\,\mathscr D^a\tau\,\Big(\mathscr D^b\mathscr D_b\bar\tau-\frac{i}{\mathrm{Im}\,\tau}\mathscr D_b\bar\tau\,\mathscr D^b\bar\tau\Big)\nonumber\\
&-\frac{i}{12}\mathscr D_a\tau\,\mathscr D^a\bar\tau\,F^{-I\,cd}F^{-J}_{cd}\,(\eta_{IJ}-\mathcal M_{IJ})-\frac{i}{4}\mathscr D_a\tau\,\mathscr D^a\tau\,F^{+I\,cd}F^{+J}_{cd}\,(\eta_{IJ}-\mathcal M_{IJ})\nonumber\\
&-\frac{i\,(\mathrm{Im}\,\tau)^{2}}{2}F^{-I\,a[b}F^{-J}{}_a{}^{c]}\,(\eta_{IK}-\mathcal M_{IK})\,\mathscr D_b\mathcal M^K{}_L\,\mathscr D_c\mathcal M^L{}_J\nonumber\\
&+\frac{i\,(\mathrm{Im}\,\tau)^{2}}{8}F^{-I\,ab}F^{-J}_{ab}\,(\eta_{IK}-\mathcal M_{IK})\,\mathscr D_c\mathcal M^K{}_L\,\mathscr D^c\mathcal M^L{}_J\nonumber\\
&-\frac{i\,(\mathrm{Im}\,\tau)^{2}}{96}F^{-I\,ab}F^{-J}_{ab}\,(\eta_{IJ}-\mathcal M_{IJ})\,\mathscr D_c\mathcal M^K{}_L\,\mathscr D^c\mathcal M^L{}_K\nonumber\\
&+\frac{i\,(\mathrm{Im}\,\tau)^{3}}{8}F^{-I\,ab}F^{-J}_{ab}F^{-K\,cd}F^{-L}_{cd}\,(\eta_{IK}-\mathcal M_{IK})\,(\eta_{JL}-\mathcal M_{JL})\nonumber\\
&-\frac{i\,(\mathrm{Im}\,\tau)^{3}}{16}F^{-I\,ab}F^{-J}_{ab}F^{-K\,cd}F^{-L}_{cd}\,(\eta_{IJ}-\mathcal M_{IJ})\,(\eta_{KL}-\mathcal M_{KL})\,,\label{eq:X1}
\end{align}
and
\begin{align}
X_2=&-\frac{(\mathrm{Im}\,\tau)^{4}}{8}F^{-I\,ab}F^{-J}_{ab}F^{-K\,cd}F^{-L}_{cd}\,(\eta_{IK}-\mathcal M_{IK})\,(\eta_{JL}-\mathcal M_{JL})\nonumber\\
&+\frac{(\mathrm{Im}\,\tau)^{4}}{16}F^{-I\,ab}F^{-J}_{ab}F^{-K\,cd}F^{-L}_{cd}\,(\eta_{IJ}-\mathcal M_{IJ})\,(\eta_{KL}-\mathcal M_{KL})\,.\label{eq:X2}
\end{align}

\section{Corrections to the coset scalar and Einstein equations}\label{cos_ein_corr}

In this appendix we give the corrections induced by the conformal supergravity Lagrangian \eqref{eq:BosLag} to the field equations of the coset scalars and of the metric, which are used in Section~\ref{cons_trunc}. We consider pure supergravity, \textit{i.e.}\ $n_V=0$, with a constant holomorphic function, which we set to $\mathcal H=1$. We only consider the corrections obtained by varying $\mathcal L_{\text{CSG}}$ at fixed auxiliary fields, evaluated on the leading-order solutions $\Phi^{(0)}$, so that $E_{ij}$, $D^{ij}{}_{kl}$ and $R(V)_{ab}{}^i{}_j$ vanish. To lighten the notation, we write here $T_{ab}{}^{ij}$ instead of $T^{(0)}_{ab}{}^{ij}$, and we use the shorthand notation
\begin{equation}
T^{ij}\cdot T^{kl}:=T_{ab}{}^{ij}\,T^{ab\,kl}\,,\qquad P\cdot\bar P:=P_a\bar P^a\,,\qquad P^2:=P_aP^a\,,\qquad \bar P^2:=\bar P_a\bar P^a\,.
\end{equation}

The quantities $C_a$ and $J^a$ entering the variation \eqref{eq:dLCSG} of $\mathcal L_{\text{CSG}}$ with respect to the coset scalars are given by
\begin{align}
C_a=&-2\,\mathscr D_a\mathscr D^b\bar P_b+4\,R_{ab}\bar P^b-\frac43\,R\,\bar P_a+4\,P_a\bar P^2+\frac43\,P^b\bar P_b\,\bar P_a\nonumber\\
&+8\,\bar P_b\,T_{ac\,ij}T^{bc\,ij}+\frac12\,\mathscr D_a\big(T^{ij}\cdot T^{kl}\big)\varepsilon_{ijkl}\,,\label{eq:Ca}\\[2mm]
J^a=&\;8i\,\big(T^{ab\,ij}\,\mathscr D^cT_{cb\,ij}-T^{ab}{}_{ij}\,\mathscr D^cT_{cb}{}^{ij}\big)+4i\,\big(\bar P^a\,\mathscr D_bP^b-P^a\,\mathscr D_b\bar P^b\big)\nonumber\\
&+2i\,\big(P^a\,T^{ij}\cdot T^{kl}\,\varepsilon_{ijkl}-\bar P^a\,T_{ij}\cdot T_{kl}\,\varepsilon^{ijkl}\big)\,,\label{eq:Ja}
\end{align}
where, in deriving \eqref{eq:Ca}, we have used the Maxwell equations \eqref{Maxwell_leading} to eliminate the divergence of $T_{ab}{}^{ij}$. Both $C_a$ and $J^a$ vanish upon using the two-derivative field equations \eqref{Peom_leading}, \eqref{Maxwell_leading} and \eqref{Einstein_leading_1}.

The corrections to the Einstein equations read
\begin{align}
\mathcal K^{\mu\nu}=&\;2\,\mathscr D_\rho\mathscr D_\sigma C^{\rho\mu\sigma\nu}-C^{\rho\mu\sigma\nu}R_{\rho\sigma}\nonumber\\
&+\Big[\,8\,T^{\mu\sigma\,ij}\,\mathscr D^\nu\mathscr D_\rho T^\rho{}_{\sigma\,ij}+4\,\mathscr D_\rho T^{\rho\mu\,ij}\,\mathscr D_\sigma T^{\sigma\nu}{}_{ij}+8\,T^{\rho\mu\,ij}\,\mathscr D_\rho\mathscr D_\sigma T^{\sigma\nu}{}_{ij}\nonumber\\
&\qquad-2\,\mathscr D^\mu\mathscr D_\rho\big(T^{\nu\sigma\,ij}T^\rho{}_{\sigma\,ij}\big)-2\,R_\rho{}^\mu{}_\sigma{}^\nu\,T^{\rho\tau\,ij}T^\sigma{}_{\tau\,ij}-2\,R_\rho{}^\mu\,T^{\rho\sigma\,ij}T^\nu{}_{\sigma\,ij}\nonumber\\
&\qquad+\mathscr D^2\big(T^{\mu\sigma\,ij}T^\nu{}_{\sigma\,ij}\big)-2\,R_{\rho\sigma}\,T^{\mu\rho\,ij}T^{\nu\sigma}{}_{ij}+2\,\bar P^\mu\,\mathscr D^\nu\mathscr D_\rho P^\rho\nonumber\\
&\qquad-4\,R^\mu{}_\rho\,P^\rho\bar P^\nu-2\,\mathscr D^\mu P^\nu\,\mathscr D_\rho\bar P^\rho-2\,\bar P^\rho\,\mathscr D_\rho\mathscr D^\mu P^\nu+\frac23\,\mathscr D^\mu\mathscr D^\nu\big(P\cdot\bar P\big)\nonumber\\
&\qquad+\frac23\,R\,P^\mu\bar P^\nu+\frac23\,R^{\mu\nu}\,P\cdot\bar P-2\,\mathscr D^\rho\big(P_\sigma T^{\sigma\mu\,ij}\big)\,T^\nu{}_\rho{}^{kl}\,\varepsilon_{ijkl}\nonumber\\
&\qquad+2\,\mathscr D^\mu\big(P_\sigma T^{\sigma\rho\,ij}\big)\,T^\nu{}_\rho{}^{kl}\,\varepsilon_{ijkl}-2\,P^\mu\,T^\nu{}_\rho{}^{ij}\,\mathscr D_\sigma T^{\sigma\rho\,kl}\,\varepsilon_{ijkl}\nonumber\\
&\qquad-\frac12\,\mathscr D^\mu\big(T^{ij}\cdot T^{kl}\big)\,P^\nu\,\varepsilon_{ijkl}-2\,P^2\,\bar P^\mu\bar P^\nu-\frac23\,\big(P\cdot\bar P\big)\,P^\mu\bar P^\nu\nonumber\\
&\qquad-16\,P^\mu\bar P^\rho\,T^{\nu\sigma}{}_{ij}T_{\rho\sigma}{}^{ij}-8\,P_\rho\bar P_\sigma\,T^{\mu\rho}{}_{ij}T^{\nu\sigma\,ij}+\text{h.c.}\Big]\nonumber\\
&+g^{\mu\nu}\Big[-2\,\mathscr D_\rho T^{\rho\sigma\,ij}\,\mathscr D_\tau T^\tau{}_{\sigma\,ij}-4\,T^{\rho\sigma\,ij}\,\mathscr D_\rho\mathscr D_\tau T^\tau{}_{\sigma\,ij}+\mathscr D_\rho\mathscr D_\sigma\big(T^{\rho\tau\,ij}T^\sigma{}_{\tau\,ij}\big)\nonumber\\
&\qquad+R_{\rho\sigma}\,T^{\rho\tau\,ij}T^\sigma{}_{\tau\,ij}-\frac12\,\big(T_{ij}\cdot T_{kl}\big)\big(T^{ij}\cdot T^{kl}\big)+\frac12\,\big(T_{ij}\cdot T_{kl}\big)\big(T^{jk}\cdot T^{li}\big)\nonumber\\
&\qquad-\bar P^\rho\,\mathscr D_\rho\mathscr D_\sigma P^\sigma+R_{\rho\sigma}\,P^\rho\bar P^\sigma+\mathscr D_\rho\mathscr D_\sigma\big(P^\rho\bar P^\sigma\big)-\frac23\,\mathscr D^2\big(P\cdot\bar P\big)\nonumber\\
&\qquad-\frac13\,R\,P\cdot\bar P-\frac12\,\mathscr D_\rho\bar P^\rho\,\mathscr D_\sigma P^\sigma-2\,T^\sigma{}_\tau{}^{kl}\,\mathscr D_\sigma\big(P_\rho T^{\rho\tau\,ij}\big)\,\varepsilon_{ijkl}\nonumber\\
&\qquad+\frac14\,\mathscr D_\rho\big(P^\rho\,T^{ij}\cdot T^{kl}\big)\,\varepsilon_{ijkl}+\frac12\,P^2\bar P^2+\frac16\,\big(P\cdot\bar P\big)^2+4\,P_\rho\bar P_\sigma\,T^\rho{}_{\tau\,ij}T^{\sigma\tau\,ij}+\text{h.c.}\Big]\,,\label{eq:Kmunu}
\end{align}
where all terms on the right-hand side are understood to be symmetrized in $\mu$ and $\nu$. These corrections also vanish upon using the two-derivative field equations.

\section{On $N=4$ conformal supergravity}
\label{app:N=4}
In this appendix we collect material on $N=4$ conformal supergravity that is needed for some of the arguments and computations in the main text. The expressions below appeared in \cite{Bergshoeff:1980is,Ciceri:2015qpa} and are reproduced here for the reader's convenience.

As in ordinary gravity, where the spin connection is a composite field determined by the vierbein, some of the $N=4$ superconformal gauge fields (see Table~\ref{table:gaugefields}) are composite. They are expressed in terms of the remaining fields through the supercovariant curvature constraints
\begin{align}
\label{eq:consapp}
R(P)_{\mu\nu}{}^a &= 0\,,\nonumber\\
e^\nu{}_b\,R(M)_{\mu\nu}{}^{ab} &= 0\,,\nonumber\\
\gamma^\mu R(Q)_{\mu\nu}{}^i &= 0\,,
\end{align}
where $R(P)$, $R(M)$ and $R(Q)$ denote the supercovariant curvatures of local translations, Lorentz transformations and $Q$-supersymmetry, respectively. These curvatures follow from the transformation rules of the corresponding gauge fields $e_\mu{}^a$, $\omega_\mu{}^{ab}$ and $\psi_\mu{}^i$, and read
\begin{align}
R(P)_{\mu\nu}{}^a &= 2\,\mathscr{D}_{[\mu}e_{\nu]}{}^a-\bar\psi_{[\mu}{}^i\gamma^a\psi_{\nu]i}\,,\nonumber\\
R(M)_{\mu\nu}{}^{ab} &= 2\,\partial_{[\mu}\omega_{\nu]}{}^{ab}-2\,\omega_{[\mu}{}^{ac}\,\omega_{\nu]c}{}^{b}-4\,e_{[\mu}{}^{[a}f_{\nu]}{}^{b]}\nonumber\\
&\quad+\tfrac12\big[\bar\psi_{[\mu}{}^i\gamma^{ab}\phi_{\nu]i}-2\,\bar\psi_{[\mu i}\,\gamma_{\nu]}\,R(Q)^{ab\,i}+2\,\bar\psi_{\mu i}\,\psi_{\nu j}\,T^{ab\,ij}+\text{h.c.}\big]\,,\nonumber\\
R(Q)_{\mu\nu}{}^i &= 2\,\mathscr{D}_{[\mu}\psi_{\nu]}{}^i-\gamma_{[\mu}\phi_{\nu]}{}^i-\tfrac12\gamma^{ab}\gamma_{[\mu}\psi_{\nu]j}\,T_{ab}{}^{ij}+\tfrac12\varepsilon^{ijkl}\,\bar\psi_{[\mu j}\,\psi_{\nu]k}\,\Lambda_l\,,\label{eq:N4curv}
\end{align}
where the derivative $\mathscr{D}_\mu$ is covariant with respect to all bosonic symmetries except conformal boosts. The three constraints in \eqref{eq:consapp} determine, respectively, the Lorentz gauge field $\omega_\mu{}^{ab}$, the conformal boosts gauge field $f_\mu{}^a$ and the $S$-supersymmetry gauge field $\phi_\mu{}^i$ in terms of the independent fields of the Weyl multiplet. Since $f_\mu{}^a$ plays an important role in our analysis, we record its bosonic part,
\begin{equation}
\label{eq:Kgf}
f_\mu{}^a = \tfrac12\,R(\omega,e)_\mu{}^a-\tfrac{1}{12}\,R(\omega,e)\,e_\mu{}^a\,,
\end{equation}
where $R(\omega,e)_\mu{}^a=R(\omega)_{\mu\nu}{}^{ab}\,e_b{}^\nu$ and $R(\omega,e)=R(\omega,e)_\mu{}^a\,e_a{}^\mu$ are the Ricci tensor and Ricci scalar of the spin connection $\omega_\mu{}^{ab}$, whose curvature $R(\omega)_{\mu\nu}{}^{ab}$ is the Riemann tensor. In addition, the chiral $U(1)$ gauge field $a_{\mu}$ is also dependent and is determined from the following supercovariant constraint,
\begin{align}\label{amuconstraint}
   \phi^{\alpha}D_{\mu}\phi_{\alpha}=-\tfrac14\bar{\Lambda}^i\gamma_\mu\Lambda_i 
\end{align}

The remaining supercovariant curvatures, $R(V)$, $R(S)$, $R(K)$ and $R(D)$, associated with the $SU(4)$ R-symmetry, $S$-supersymmetry, conformal boosts and dilatations, follow in the same way from the transformations of the corresponding gauge fields. We display only $R(V)$, which enters the Lagrangian \eqref{eq:BosLag},
\begin{align}
R(V)_{\mu\nu}{}^i{}_j &= 2\,\partial_{[\mu}V_{\nu]}{}^i{}_j-2\,V_{[\mu}{}^i{}_k\,V_{\nu]}{}^k{}_j+\Big(-\bar\psi_{[\mu}{}^i\phi_{\nu]j}-\bar\psi_{[\mu}{}^k\gamma_{\nu]}\chi^i{}_{kj}+\tfrac14\varepsilon_{jkmn}E^{ik}\,\bar\psi_\mu{}^m\psi_\nu{}^n\nonumber\\
&\quad+\tfrac16\,E^{ik}\,\bar\psi_{[\mu j}\gamma_{\nu]}\Lambda_k-\tfrac14\varepsilon^{iklm}\,\bar\psi_{[\mu k}\,\gamma\cdot T_{lj}\,\gamma_{\nu]}\Lambda_m-\tfrac13\,\bar\psi_{[\mu}{}^i\gamma_{\nu]}\slashed{P}\Lambda_j\nonumber\\
&\quad+\tfrac18\varepsilon^{iklp}\varepsilon_{jmnp}\,\bar\psi_{[\mu}{}^m\gamma^a\psi_{\nu]k}\,\bar\Lambda_l\gamma_a\Lambda^n-\text{h.c.}-\text{trace}\Big)\,,\label{eq:RVdef}
\end{align}
where we use the shorthand notation $\gamma^a P_a=:\slashed P$. Similarly, for the fully supercovariant derivative $D_a$, we will use below $\gamma^a D_a=:\slashed D$.

Finally, we collect the supersymmetry transformations. Under $Q$-supersymmetry, with parameter $\epsilon^i$, the independent gauge fields of the Weyl multiplet transform as
\begin{align}
\label{eq:Q-trans-gauge}
\delta_Q e_\mu{}^a &= \bar\epsilon^i\gamma^a\psi_{\mu i}+\text{h.c.}\,,\nonumber\\
\delta_Q \psi_\mu{}^i &= 2\,\mathscr{D}_\mu\epsilon^i-\tfrac12\gamma^{ab}T_{ab}{}^{ij}\gamma_\mu\epsilon_j+\varepsilon^{ijkl}\,\bar\psi_{\mu j}\,\epsilon_k\,\Lambda_l\,,\nonumber\\
\delta_Q b_\mu &= \tfrac12\bar\epsilon^i\phi_{\mu i}+\text{h.c.}\,,\nonumber\\
\delta_Q V_\mu{}^i{}_j &= \bar\epsilon^i\phi_{\mu j}+\bar\epsilon^k\gamma_\mu\chi^i{}_{kj}-\tfrac12\varepsilon_{jkmn}E^{ik}\,\bar\epsilon^m\psi_\mu{}^n-\tfrac16\,E^{ik}\,\bar\epsilon_j\gamma_\mu\Lambda_k\nonumber\\
&\quad+\tfrac14\varepsilon^{iklm}\,T^{ab}{}_{jk}\,\bar\epsilon_l\gamma_{ab}\gamma_\mu\Lambda_m+\tfrac13\bar\epsilon^i\gamma_\mu\slashed{P}\Lambda_j\nonumber\\
&\quad-\tfrac14\varepsilon^{iklp}\varepsilon_{jmnp}\,\bar\epsilon^m\gamma_a\psi_{\mu k}\,\bar\Lambda_l\gamma^a\Lambda^n-(\text{h.c.; traceless})\,.
\end{align}
while the transformations of the remaining fields read
\begin{align}\label{eq:Q-trans-matter}
\delta_Q \phi_\alpha &= -\bar\epsilon^i\Lambda_i\,\varepsilon_{\alpha\beta}\,\phi^\beta\,,\nonumber\\
\delta_Q \Lambda_i &= -2\,\slashed{\bar P}\,\epsilon_i+E_{ij}\,\epsilon^j+\tfrac12\varepsilon_{ijkl}\,T_{bc}{}^{kl}\gamma^{bc}\epsilon^j\,,\nonumber\\
\delta_Q E_{ij} &= 2\,\bar\epsilon_{(i}\slashed{D}\Lambda_{j)}-2\,\bar\epsilon^k\chi^{mn}{}_{(i}\,\varepsilon_{j)kmn}-\bar\Lambda_i\Lambda_j\,\bar\epsilon_k\Lambda^k+2\,\bar\Lambda_k\Lambda_{(i}\,\bar\epsilon_{j)}\Lambda^k\,,\nonumber\\
\delta_Q T_{ab}{}^{ij} &= 2\,\bar\epsilon^{[i}R(Q)_{ab}{}^{j]}+\tfrac12\bar\epsilon^k\gamma_{ab}\chi^{ij}{}_k+\tfrac14\varepsilon^{ijkl}\,\bar\epsilon_k\gamma^c\gamma_{ab}D_c\Lambda_l-\tfrac16\,E^{k[i}\,\bar\epsilon^{j]}\gamma_{ab}\Lambda_k+\tfrac13\bar\epsilon^{[i}\gamma_{ab}\slashed{\bar P}\,\Lambda^{j]}\,,\nonumber\\
\delta_Q \chi^{ij}{}_k &= -\tfrac12\gamma^{ab}\slashed{D}T_{ab}{}^{ij}\,\epsilon_k-\gamma^{ab}R(V)_{ab}{}^{[i}{}_k\,\epsilon^{j]}-\tfrac12\varepsilon^{ijlm}\,\slashed{D}E_{kl}\,\epsilon_m+D^{ij}{}_{kl}\,\epsilon^l\nonumber\\
&\quad-\tfrac14\varepsilon_{klmn}E^{l[i}\,\gamma^{ab}T_{ab}{}^{mn}\,\epsilon^{j]}+\tfrac12\,E_{kl}\,E^{l[i}\,\epsilon^{j]}-\tfrac12\varepsilon^{ijlm}\,\slashed{\bar P}\,\gamma_{ab}T^{ab}{}_{kl}\,\epsilon_m\nonumber\\
&\quad+\tfrac14\gamma^a\epsilon_n\big[2\,\varepsilon^{ijln}\bar\chi^m{}_{lk}-\varepsilon^{ijlm}\bar\chi^n{}_{lk}\big]\gamma_a\Lambda_m
+\tfrac14\epsilon^{[i}\big[2\,\bar\Lambda^{j]}\slashed{D}\Lambda_k+\bar\Lambda_k\slashed{D}\Lambda^{j]}\big]\nonumber\\
&\quad-\tfrac14\gamma^{ab}\epsilon^{[i}\big(2\,\bar\Lambda^{j]}\gamma_a D_b\Lambda_k-\bar\Lambda_k\gamma_a D_b\Lambda^{j]}\big)-\tfrac{5}{12}\varepsilon^{ijlm}\,\Lambda_m\,\bar\epsilon_l\big(E_{kn}\Lambda^n-2\,\slashed{P}\Lambda_k\big)\nonumber\\
&\quad+\tfrac{1}{12}\varepsilon^{ijlm}\,\Lambda_m\,\bar\epsilon_k\big(E_{ln}\Lambda^n-2\,\slashed{P}\Lambda_l\big)-\tfrac12\gamma^{ab}T_{ab}{}^{ij}\,\gamma^c\epsilon_{[k}\,\bar\Lambda^l\gamma_c\Lambda_{l]}\nonumber\\
&\quad-\tfrac12\gamma^{ab}T_{ab}{}^{l[i}\,\gamma^c\epsilon_{[k}\,\bar\Lambda^{j]}\gamma_c\Lambda_{l]}+\tfrac12\epsilon^{[i}\,\bar\Lambda^{j]}\Lambda^m\,\bar\Lambda_k\Lambda_m-(\text{traces})\,,\nonumber\\
\delta_Q D^{ij}{}_{kl} &= -4\,\bar\epsilon^{[i}\slashed{D}\chi^{j]}{}_{kl}+\varepsilon_{klmn}\,\bar\epsilon^{[i}\big[-2\,E^{j]p}\chi^{mn}{}_p+\tfrac12\gamma^{ab}T_{ab}{}^{mn}\stackrel{\leftrightarrow}{\slashed{D}}\Lambda^{j]}+\tfrac13\,E^{j]m}E^{np}\Lambda_p\nonumber\\
&\quad-\tfrac23\,\slashed{\bar P}\,\Lambda^m E^{j]n}+\tfrac12\gamma^{ab}T_{ab}{}^{mn}\,\Lambda_p\,\bar\Lambda^{j]}\Lambda^p\big]\nonumber\\
&\quad+\bar\epsilon^{[i}\big[2\,\gamma^a\chi^m{}_{kl}\,\bar\Lambda^{j]}\gamma_a\Lambda_m+2\,\slashed{\bar P}\,\gamma_{ab}T^{ab}{}_{kl}\,\Lambda^{j]}+\tfrac23\,\Lambda_{[k}E_{l]m}\,\bar\Lambda^{j]}\Lambda^m+\tfrac13\gamma^{ab}\slashed{P}\Lambda^{j]}\,\bar\Lambda_k\gamma_{ab}\Lambda_l\big]\nonumber\\
&\quad+6\,\varepsilon^{ijmn}\,\bar\epsilon^p\,T^{ab}{}_{kl}\,T_{ab[mn}\Lambda_{p]}+(\text{h.c.; traceless})\,.
\end{align}
Under $S$-supersymmetry transformations, with parameter $\eta^i$, we have
\begin{align}
\label{eq:S-trans}
\delta_S e_\mu{}^a &= 0\,,\nonumber\\
\delta_S \psi_\mu{}^i &= -\gamma_\mu\eta^i\,,\nonumber\\
\delta_S b_\mu &= -\tfrac12\bar\psi_\mu{}^i\eta_i+\text{h.c.}\,,\nonumber\\
\delta_S V_\mu{}^i{}_j &= -\big(\bar\psi_\mu{}^i\eta_j-\tfrac14\delta^i{}_j\,\bar\psi_\mu{}^k\eta_k\big)-\text{h.c.}\,,\nonumber\\
\delta_S \phi_\alpha &= 0\,,\nonumber\\
\delta_S \Lambda_i &= 0\,,\nonumber\\
\delta_S E_{ij} &= 2\,\bar\eta_{(i}\Lambda_{j)}\,,\nonumber\\
\delta_S T_{ab}{}^{ij} &= -\tfrac14\varepsilon^{ijkl}\,\bar\eta_k\gamma_{ab}\Lambda_l\,,\nonumber\\
\delta_S \chi^{ij}{}_k &= \tfrac12\,T_{ab}{}^{ij}\,\gamma^{ab}\eta_k+\tfrac13\delta^{[i}{}_k\,T_{ab}{}^{j]l}\,\gamma^{ab}\eta_l-\tfrac12\varepsilon^{ijlm}E_{kl}\,\eta_m-\tfrac18\bar\Lambda_k\gamma^a\Lambda^{[i}\,\gamma_a\eta^{j]}\nonumber\\
&\quad+\tfrac{1}{24}\delta^{[i}{}_k\big(\bar\Lambda_l\gamma^a\Lambda^l\,\gamma_a\eta^{j]}-\bar\Lambda_l\gamma^a\Lambda^{j]}\,\gamma_a\eta^l\big)\,,\nonumber\\
\delta_S D^{ij}{}_{kl} &= 0\,.
\end{align}

\section{Solving the $D^{ij}{}_{kl}$ field equation}
\label{app:Deom}
In this appendix, we solve the field equation \eqref{eq:intc1} for the scalars $\varphi^I_{ij}$ to all orders in $\lambda$. We show that the corrections $\varphi^{I(n)}_{ij}$ with $n\geq1$ are determined in terms of the leading-order solution $\varphi^{I(0)}_{ij}$, which satisfies the undeformed constraint \eqref{eq:phi0cons} and carries all the physical scalars. We keep $n_V$ arbitrary, with $\eta_{IJ}$ given by \eqref{eq:etamatter}.

We treat tensors $X^{ij}{}_{kl}$ that are antisymmetric in $[ij]$ and in $[kl]$ as matrices, with product $(XY)^{ij}{}_{kl}:=X^{ij}{}_{mn}Y^{mn}{}_{kl}$ and unit $\mathbb I^{ij}{}_{kl}:=\delta^i_{[k}\delta^j_{l]}$. In this notation, \eqref{eq:intc1} reads
\begin{equation}
\varphi^{ijI}\varphi^J_{kl}\,\eta_{IJ}=-\frac{1}{\kappa^2}\big(\mathbb I-\lambda\kappa^2\,\mathbb D\big)^{ij}{}_{kl}\,.\label{eq:intc1mat}
\end{equation}
Its general solution is
\begin{equation}
\varphi^{ijI}=S^{ij}{}_{kl}\,\varphi^{klI(0)}\,,\qquad S:=\big(\mathbb I-\lambda\kappa^2\,\mathbb D\big)^{1/2}=\mathbb I-\frac{\lambda\kappa^2}{2}\,\mathbb D-\frac{\lambda^2\kappa^4}{8}\,\mathbb D\,\mathbb D+\mathcal O(\lambda^3)\,,\label{eq:Dsol}
\end{equation}
where $\varphi^{I(0)}_{ij}$ is any solution of \eqref{eq:phi0cons}, and $S$ is defined by its power series in $\lambda\kappa^2\,\mathbb D$. To verify this, note that $S$ satisfies the same reality and duality conditions as $\mathbb D$.\footnote{These are the conditions on $D^{ij}{}_{kl}$ listed in Table~\ref{table:gaugefields}, except for tracelessness. They hold for $\mathbb D^{ij}{}_{kl}$, which belongs to the $\mathbf{20}^\prime$, and therefore for any real power series in $\mathbb D$. Equivalently, in a real basis of the $\mathbf{6}$ of $\mathrm{SU}(4)$, $\mathbb D$ and $S$ are real symmetric $6\times6$ matrices acting on the six real components of each $\varphi^I_{ij}$.} Hence, \eqref{eq:Dsol} is compatible with the pseudo-reality condition of the scalars and implies $\varphi^I_{ij}=\varphi^{I(0)}_{kl}\,S^{kl}{}_{ij}$. Using \eqref{eq:phi0cons}, the left-hand side of \eqref{eq:intc1mat} then becomes $-\kappa^{-2}(SS)^{ij}{}_{kl}$, which is the right-hand side. Conversely, for any solution of \eqref{eq:intc1}, $\varphi^{klI(0)}:=(S^{-1})^{kl}{}_{ij}\,\varphi^{ijI}$ solves \eqref{eq:phi0cons}.

Since $\mathbb D$ depends on the fields, \eqref{eq:Dsol} is an implicit equation for $\varphi^I_{ij}$. However, $\mathbb D$ always comes with a factor of $\lambda$, so that \eqref{eq:Dsol} determines the corrections $\varphi^{I(n)}_{ij}$ recursively. Expanding $\mathbb D=\sum_n\lambda^n\,\mathbb D^{(n)}$, where $\mathbb D^{(n)}$ is obtained by substituting \eqref{eq:solhd} in \eqref{Xdef}, one finds
\begin{align}
\varphi^{ijI(1)}&=-\frac{\kappa^2}{2}\,\mathbb D^{(0)ij}{}_{kl}\,\varphi^{klI(0)}\,,\nonumber\\
\varphi^{ijI(2)}&=-\frac{\kappa^2}{2}\Big(\mathbb D^{(1)ij}{}_{kl}+\frac{\kappa^2}{4}\,\mathbb D^{(0)ij}{}_{mn}\,\mathbb D^{(0)mn}{}_{kl}\Big)\varphi^{klI(0)}\,,\label{eq:phi12}
\end{align}
and more generally $\varphi^{I(n)}_{ij}$ only involves $\varphi^{I(0)}_{ij}$ and the $\mathbb D^{(m)}$ with $m<n$.

If \eqref{eq:intc1} is instead solved order by order, the equation at order $\lambda^n$ is linear in $\varphi^{I(n)}_{ij}$. It only determines $\varphi^{I(n)}_{ij}$ up to solutions $\delta\varphi^I_{ij}$ of the homogeneous equation
\begin{equation}
\varphi^{ijI(0)}\,\delta\varphi^J_{kl}\,\eta_{IJ}+\delta\varphi^{ijI}\,\varphi^{J(0)}_{kl}\,\eta_{IJ}=0\,,\label{eq:Dhom}
\end{equation}
which is the linearization of \eqref{eq:phi0cons}. Its solutions are $\delta\varphi^I_{ij}=\mathcal T^I{}_J\,\varphi^{J(0)}_{ij}$ with $\mathcal T_{IJ}=-\mathcal T_{JI}$, where $\mathcal T_{IJ}:=\eta_{IK}\,\mathcal T^K{}_J$. They span a $(15+6n_V)$-dimensional space, which consists of infinitesimal $\mathrm{SU}(4)$ transformations of $\varphi^{I(0)}_{ij}$ and variations of the $6n_V$ physical scalars. These can therefore be absorbed into a redefinition of $\varphi^{I(0)}_{ij}$, which is not fixed by \eqref{eq:intc1} in the first place. In \eqref{eq:Dsol}, this freedom is fixed by the definition $\varphi^{klI(0)}:=(S^{-1})^{kl}{}_{ij}\,\varphi^{ijI}$, and no such terms appear.

Finally, since $S$ is invertible and only acts on the $\mathrm{SU}(4)$ indices, $\varphi^I_{ij}$ and $\varphi^{I(0)}_{ij}$ span the same six-dimensional subspace of $\mathbb R^{6+n_V}$. This subspace fixes $\mathcal M^{IJ}$, and therefore the point of the coset \eqref{eq:coset}. The physical scalars are thus entirely carried by $\varphi^{I(0)}_{ij}$, while the corrections $\varphi^{I(n)}_{ij}$ with $n\geq1$ are composite. Moreover, $S$ is an $\mathrm{SU}(4)$ tensor, so that $\varphi^{I(0)}_{ij}$ transforms as $\varphi^I_{ij}$ under $\mathrm{SU}(4)$, and the $\mathrm{SU}(4)$ gauge can be fixed on $\varphi^{I(0)}_{ij}$, as done in Sections~\ref{sec:incl-count} and~\ref{sec:add_vec}.

\end{appendix}
\bibliography{references}
\bibliographystyle{utphys}
\end{document}